\documentclass[manuscript,acmsmall,nonacm,natbib=false]{acmart}
\usepackage{tabularx}
\usepackage{graphicx}
\newlength{\resultstableheight}
\AtBeginDocument{\setlength{\resultstableheight}{0.75\textwidth}}

\RequirePackage[datamodel=acmdatamodel,style=acmnumeric]{biblatex}
\DeclareSourcemap{\maps[datatype=bibtex]{
  \map{\step[fieldset=isbn, null]}
  \map{\step[fieldsource=booktitle, final]
       \step[fieldset=eventtitle, null]
       \step[fieldset=eventdate, null]
       \step[fieldset=venue, null]}
  \map{\step[fieldsource=date, match=\regexp{\A(\d{4}).*\Z}, replace=\regexp{$1}]}
  \map{\step[fieldset=month, null]}
  \map{\pertype{inproceedings}
       \step[fieldset=location, null]
       \step[fieldset=publisher, null]
       \step[fieldset=editor, null]}
  \map{\step[fieldset=urldate, null]}
  \map{\pernottype{online}\pernottype{software}\pernottype{misc}\pernottype{unpublished}
       \step[notfield=eprint, final]
       \step[fieldset=url, null]} 
}}

\AtBeginDocument{%
  }

\begin{document}

\title[Can We Rely On Visual Quality Models When Assessing VSR Methods?]{Can We Rely On Visual Quality Models When Assessing Video Super-Resolution Methods? Two Subjective Datasets and a Cross-Dataset Benchmark}

\author{Benjamin Herb}
\affiliation{%
  \institution{RWTH Aachen University}
  \country{Germany}}
\email{herb@ient.rwth-aachen.de}

\author{Steve G{\"o}ring}
\affiliation{%
  \institution{Technische Universität Ilmenau}
  \country{Germany}
}
\email{steve.goering@tu-ilmenau.de}

\author{Alexander Raake}
\affiliation{%
  \institution{RWTH Aachen University}
  \country{Germany}
}
\email{raake@ient.rwth-aachen.de}

\author{Rakesh Rao Ramachandra Rao}
\affiliation{%
  \institution{RWTH Aachen University}
  \country{Germany}
}
\email{rao@ient.rwth-aachen.de}

\renewcommand{\shortauthors}{Herb et al.}

\begin{abstract}
Video super-resolution (VSR) has seen rapid development in recent years, with deep-learning- and especially diffusion-based methods showing remarkable abilities to recover detail and improve upon conventional upscaling methods.
In this paper, we investigate whether existing video quality models can be used to assess the performance of these VSR methods by comparing model predictions with results from subjective tests. 
For this, two subjective quality datasets are introduced. 
The first study (AVT-VSR-1) compares six upscaling methods (Lanczos, Rhea, SCST, DOVE, SeedVR2, Starlight Mini) used to upscale both compressed (AV1 and DCVC-RT) and uncompressed low-resolution videos from 360p and 720p to 4K/UHD-1.
The second study (AVT-VSR-2) includes a wider selection of methods ranging from conventional (Lanczos) and classic deep-learning-based (Real-ESRGAN, SwinIR, RealBasicVSR) to diffusion-based (DOVE, SeedVR2, FlashVSR, SparkVSR) upscaling methods, used to upscale compressed (AV1) videos from 270p to 1080p.
The results are analyzed together with four additional datasets using 35 video and image quality models to assess how well they generalize for this new use case.
None of the tested full- and no-reference models perform well enough to be used for comparing super-resolution methods, with no model exceeding an average Spearman correlation of 0.79 for within-sequence comparisons.
Further analysis also shows consistent biases for the different upscalers, making even the better performing models unreliable.
The reference, degraded, and upscaled videos as well as the user ratings and model scores are made available with the paper as open data.

\end{abstract}

\maketitle

\section{Introduction}

Deep-learning-based video super-resolution (VSR) has been an active field of research with especially diffusion-based methods becoming more prevalent over the last few years~\cite{shi_selfsupervisedcontrolnetspatiotemporal_2025, chen_doveefficientonestep_2025, wang_seedvr2onestepvideo_2026, zhuang_flashvsrrealtimediffusionbased_2026, yu_sparkvsrinteractivevideo_2026}.
VSR has a lot of potential for restoring high-quality videos in applications where only low-resolution, compressed or otherwise degraded videos are available, such as smartphone capture or video streaming. %
Subjective assessment through user studies has traditionally been used to assess the visual quality of new processing methods.
However, these are harder to replicate and can get both expensive and time-consuming, especially when comparing a large range of methods, which is why instrumental quality models are often used for this purpose~\cite{shi_selfsupervisedcontrolnetspatiotemporal_2025, chen_doveefficientonestep_2025}.
Previous research \cite{borisov_vsrqadvideosuperresolution_2026} has shown much weaker performance of instrumental models in the context of super-resolution compared to video compression tasks. 
This calls into question the reliance of new VSR methods on metrics alone to evaluate performance \cite{shi_selfsupervisedcontrolnetspatiotemporal_2025, chen_doveefficientonestep_2025} and raises the question of whether video quality models sufficiently capture the new degradations introduced by these methods, such as added details not present in the original source material. 
While conventional VSR methods have been evaluated in several subjective studies~\cite{zhou_databasemodelvisual_2024, molodetskikh_aim2024challenge_2025, borisov_vsrqadvideosuperresolution_2026, lebreton_doessuperresolutionsurvive_2026}, none included diffusion-based VSR methods (only one includes a single diffusion-based image SR method~\cite{lebreton_doessuperresolutionsurvive_2026}) or resolutions over 1080p.
This paper addresses these gaps through two subjective quality evaluation studies using several recent VSR methods, a diverse set of sources and source degradations, and upscaling to both Full-HD and 4K/UHD-1.
The results are used together with the four public VSR datasets to evaluate the accuracy of existing quality models.

This work builds on the conference paper ``How Accurate are Video Quality Models for Diffusion-Based Video Super-Resolution?'' \cite{herb_howaccurateare_2026} from QoMEX 2026.
The dataset introduced in that paper (AVT-VQDB-UHD-1-VSR, in this paper referred to as AVT-VSR-1 for clarity) is supplemented with a second, more general subjective dataset, AVT-VSR-2.
Both datasets are available as open data for future research\footnote{\url{https://github.com/Telecommunication-Telemedia-Assessment/AVT-VQDB-UHD-1-VSR}}\footnote{\url{https://github.com/Telecommunication-Telemedia-Assessment/AVT-VSR-2}}.
A large set of quality models is applied to these datasets as well as to four additional publicly available VSR datasets to assess whether the results generalize.

\section{Related Work}

This section introduces key background concepts and categorization schemes for super-resolution and visual quality modeling, and reviews existing VSR quality datasets that motivate our own.

\begin{table}[tb]
\centering
\scriptsize
\setlength{\tabcolsep}{4pt} %
\renewcommand{\tabularxcolumn}[1]{m{#1}} %
\renewcommand{\arraystretch}{1.2}
\begin{tabularx}{\linewidth}{l|c|c|c|>{\centering\arraybackslash\hsize=1.1\hsize}X|>{\centering\arraybackslash\hsize=0.9\hsize}X}
\toprule
\textbf{Name} & \textbf{Year} & \textbf{Type} & \textbf{Backbone} & \textbf{Architecture} & \textbf{Evaluation Metrics}  \\
\midrule
SwinIR \cite{liang_swinirimagerestoration_2021}               & 2021 & ISR & Transformer & Swin Transformer \cite{liu_swintransformerhierarchical_2021} & PSNR, SSIM \\
RealESRGAN~\cite{wang_realesrgantrainingrealworld_2021}       & 2021 & ISR & CNN         & ESRGAN \cite{wang_esrganenhancedsuperresolution_2019} + Degradation Pipeline & \textit{None (Purely Visual)} \\
RealBasicVSR \cite{chan_investigatingtradeoffsrealworld_2022} & 2022 & VSR & CNN         &  BasicVSR \cite{chan_basicvsrsearchessential_2021} + Input Cleaning & NRQM, NIQE, PI, BRISQUE \\
Topaz Rhea & 2024 & VSR & N/A & Commercial Model & N/A \\
Topaz Starlight Mini & 2025 & VSR & Diffusion & Commercial Model & N/A \\
SCST \cite{shi_selfsupervisedcontrolnetspatiotemporal_2025}   & 2025 & VSR & Diffusion  & Stable Diffusion (Image) + 3D-Mamba & PSNR, SSIM, LPIPS, DISTS, CLIP-IQA+, MUSIQ, NIQE, Dover \\
DOVE \cite{chen_doveefficientonestep_2025}                    & 2025 & VSR & Diffusion   & Partially retrained CogVideoX (Video) & PSNR, SSIM, LPIPS, DISTS, ClipIQA, FasterVQA, Dover\\
SeedVR2 \cite{wang_seedvr2onestepvideo_2026}                  & 2025 & VSR & Diffusion   & Distilled from SeedVR (Video) \cite{wang_seedvrseedinginfinity_2025} & PSNR, SSIM, LPIPS, DISTS, NIQE, MUSIQ, CLIP-IQA+, Dover \\
FlashVSR \cite{zhuang_flashvsrrealtimediffusionbased_2026}    & 2025 & VSR & Diffusion   & Wan2.1 (Video) + Three Stage Distillation + Small Conditional Decoder & PSNR, SSIM, LPIPS, NIQE, MUSIQ, CLIP-IQA+, Dover \\
SparkVSR \cite{yu_sparkvsrinteractivevideo_2026}              & 2026 & VSR & Diffusion   & CogVideoX (Video) + ISR Keyframes (e.g. PiSA-SR or Nano-Banana-Pro)  & PSNR, SSIM, LPIPS, MUSIQ, ClipIQA, FasterVQA, Dover \\
\bottomrule
\end{tabularx}

\caption[Overview of image and video super-resolution methods]{Overview of the image (ISR) and video super-resolution (VSR) methods that are used for video upscaling in the proposed datasets. The evaluation metrics are the ones used to compare with other SR methods in each respective paper.}
\label{tab:upscaling_methods}
\end{table}

\subsection{Super-Resolution Methods}\label{sec:vsr-methods}

A wide variety of approaches have been proposed for the task of reconstructing a high-resolution (HR) video from a low-resolution (LR) input.
Table \ref{tab:upscaling_methods} gives a brief overview of the methods used in this paper.
From the perspective of quality evaluation, the main influencing factor is whether the upscaler is an image (ISR) or video super-resolution (VSR) method.
ISR methods are applied to video by only upscaling one frame at a time, leading to inter-frame inconsistencies, visible as temporal \textit{noise} in output videos.
These can severely degrade the perceived quality, while being hard to assess using instrumental methods without explicit temporal modeling.
Through processing multiple frames together, VSR models can focus on improving the inter-frame consistency.
Although VSR methods provide clear theoretical advantages through more relevant context from adjacent frames, ISR methods applied separately to each frame have shown competitive results in subjective tests \cite{naderi_icme2025grand_2025,borisov_vsrqadvideosuperresolution_2026}.
Furthermore, models can be loosely classified by backbone (CNN, Transformer, Diffusion).
Transformers capture longer-range spatial dependencies than pure CNN-based methods, while diffusion-based methods, adapted from image or video generation tasks, can restore more complex degradations but may also introduce more complex distortions.
Recent models rely on loss-functions that allow for more deviation from the source, such as GAN losses or latent-space loss functions, instead of pure pixel-space loss functions.
This makes these models potentially very capable of restoring complex distortions and producing natural looking HR outputs, while also making it harder to evaluate the outputs through conventional methods such as PSNR.
An important factor when developing a new VSR method is the comparison with other approaches, with most authors relying on instrumental assessment methods.
The last column of Table \ref{tab:upscaling_methods} shows the evaluation metrics used by the authors of the different upscaling methods.
The methods typically still rely on PSNR and SSIM, with more recent methods using additional quality models.
Especially the authors of diffusion-based models identified that using conventional methods may not be enough and commonly tested LPIPS, DISTS, as well as NIQE, CLIP-IQA+, MUSIQ, FasterVQA, and DOVER.
However, to validate their methods, both the developers of FlashVSR~\cite{zhuang_flashvsrrealtimediffusionbased_2026} and SeedVR2~\cite{wang_seedvr2onestepvideo_2026} additionally conducted internal expert studies, with the results of the latter especially showing that the VQA models did not particularly align with the subjective results.

\subsection{Visual Quality Models}

Several full- and no-reference (FR/NR) image quality assessment (IQA) and video quality assessment (VQA) models have been proposed to automatically assess quality for different applications using various architectures.
This section introduces a selection of relevant models.
While none of them have been specifically designed for VSR validation, some are already used for this purpose (see Sec. \ref{sec:vsr-methods}).
PSNR, SSIM, and MS-SSIM typically serve as the conventional FR baseline.
Additionally, improved conventional IQA models such as PSNR-HVS~\cite{egiazarian_newfullreferencequality_2006}, NLPD~\cite{laparra_perceptualimagequality_2016}, SSIMULACRA2~\cite{jonsneyers_ssimulacra2structural_2022}, Butteraugli~\cite{jyrkialakuijala_butterauglitoolmeasuring_2016} and HaarPSI~\cite{reisenhofer_haarwaveletbasedperceptual_2018} and the VQA model ColorVideoVDP (CVVDP)~\cite{mantiuk_colorvideovdpvisualdifference_2024} focus on modeling the human visual system to better align with human quality perception.
The widely used VQA model VMAF (including the standard V0.6.1, the No-Enhancement-Gain (NEG) and updated V1 variant) relies on handcrafted features together with a support vector machine for prediction.
CNN-based FR models such as PieAPP \cite{prashnani_pieappperceptualimageerror_2018}, LPIPS (Alex and VGG)~\cite{zhang_unreasonableeffectivenessdeep_2018}, DISTS~\cite{ding_imagequalityassessment_2020}, and CompressedVQA-FR (CVQA-FR)~\cite{sun_deeplearningbased_2021} are also often used for evaluation, with LPIPS and DISTS sometimes serving as perceptual loss functions in VSR training \cite{zhuang_flashvsrrealtimediffusionbased_2026,yu_sparkvsrinteractivevideo_2026,chen_doveefficientonestep_2025}.
CVQA-HDR-FR~\cite{sun_compressedvqahdrgeneralizedfullreference_2025} works similarly to CVQA-FR, however it replaces the CNN backbone with a vision transformer.

For NR assessment, natural scene statistics-based IQA models include BRISQUE~\cite{mittal_noreferenceimagequality_2012} and NIQE~\cite{mittal_makingcompletelyblind_2013}.
Several deep learning-based NR models are used as well, covering a range of architectures.
This includes the transformer-based IQA models MUSIQ~\cite{ke_musiqmultiscaleimage_2021} and MANIQA~\cite{yang_maniqamultidimensionattention_2022} as well as the VQA models FAST-VQA~\cite{wu_fastvqaefficientendtoend_2022} / FasterVQA~\cite{wu_neighbourhoodrepresentativesampling_2023}.
MDTVSFA~\cite{li_unifiedqualityassessment_2021} uses CNN features in combination with a recurrent neural network to model temporal memory effects, UVQ (and UVQ-1.5)~\cite{wang_richfeaturesperceptual_2021} uses an ensemble of separately trained CNNs, while CompressedVQA-NR (CVQA-NR)~\cite{sun_deeplearningbased_2021} extracts statistics from CNN latents.
The IQA model CLIP-IQA+~\cite{wang_exploringclipassessing_2023} and VQA model MaxVQA~\cite{wu_explainableinthewildvideo_2023} rely on CLIP embeddings, though the latter incorporates FAST-VQA context for detail preservation.
CVQA-HDR-NR~\cite{sun_compressedvqahdrgeneralizedfullreference_2025} relies on SigLIP2 instead of CLIP.
Q-Align~\cite{wu_qalignteachinglmms_2024} and FineVQ~\cite{duan_finevqfinegraineduser_2025} employ LLMs for their prediction.
Dover~\cite{wu_exploringvideoquality_2023} combines a transformer for technical with a CNN for aesthetic assessment, while Cover~\cite{he_covercomprehensivevideo_2024} extends this by adding CLIP embeddings.

\subsection{VSR Datasets}

\begin{table}
\centering
\setlength{\tabcolsep}{4pt} %
\renewcommand{\tabularxcolumn}[1]{m{#1}} %
\renewcommand{\arraystretch}{1.3} %
\scriptsize
\newcommand{\stack}[2]{\begin{tabular}{@{}c@{}}#1\\#2\end{tabular}}
\begin{tabularx}{\linewidth}{l|c|c|c|>{\centering\arraybackslash\hsize=0.51\hsize}X|c|c|>{\centering\arraybackslash\hsize=1.49\hsize}X}
\toprule
\textbf{Name} & \textbf{Type} & \textbf{PVS} & \textbf{SRC} & \textbf{Distortions} & \textbf{Factor} & \textbf{Resolution} & \textbf{Upscalers} \\
\midrule
VSR-QAD~\cite{zhou_databasemodelvisual_2024} & \stack{Lab}{PC+ACR} & 2260 & 113 & Uncompressed, Gaussian Noise & 2/4/8$\times$ & 1920$\times$1080 & Bicubic, A+, SRGAN, ABPN, USRNet, Bayesian, RBPN, EDVR, TGA, TDAN \\
AIM-24-VSR~\cite{molodetskikh_aim2024challenge_2025} & \stack{Crowd}{PC} & 429 & 10 & H.264, H.265, AV1 & 2/4$\times$ & 960$\times$544 & RealESRGAN, RealSR, RVRT, SwinIR, BasicVSR++, IART, Topaz Nyx \\
MSU-VSRQAD~\cite{borisov_vsrqadvideosuperresolution_2026} & \stack{Crowd}{PC} & 900 & 20 & H.264, H.265, AV1 & 2/4$\times$ & 1920$\times$1080 & ATD, BSRGAN, BasicVSR++, COMISR, IART, RVRT, RealBasicVSR, RealESRGAN, RealSR, SwinIR, Topaz Nyx, Topaz \\
LS2N-IPI-SR~\cite{lebreton_doessuperresolutionsurvive_2026} & \stack{Crowd}{ACR} & 570 & 19 & H.265 \textit{(after upscaling)} & 2$\times$ & 1920$\times$1080 & Lanczos, Real-ESRGAN, RVRT, DiffBIR \\
\midrule
\textbf{AVT-VSR-1} & \stack{Lab}{ACR} & 222 & 6 & AV1, DCVC-RT, Uncompressed & 3/6$\times$ & 3840$\times$2160 & Lanczos, Rhea, SCST, DOVE, SeedVR2, Starlight Mini \\
\textbf{AVT-VSR-2} & \stack{Lab}{ACR} & 300 & 12 & AV1 & 4$\times$ & 1920$\times$1080 & Lanczos, RealESRGAN, SwinIR, RealBasicVSR, DOVE, SeedVR2, FlashVSR, SparkVSR \\
\bottomrule
\end{tabularx}
\caption{Publicly available VSR datasets as well as the two new datasets introduced in this work. For LS2N-IPI-SR and AIM-24-VSR only the size of the public parts of the datasets is reported and for LS2N-IPI-SR and MSU-VSRQAD only the VSR parts of the datasets are considered.}
\label{tab:vsr_datasets}
\end{table}

There has been a range of subjective studies and datasets focusing on image super-resolution \cite{khrulkov_neuralsidebysidepredicting_2021, zhao_learningbasedqualityassessment_2022, goring_appealpredictionai_2024}.
For this work, only studies explicitly focusing on video super-resolution are considered, as they offer inherently different challenges compared to image super-resolution.
Temporal consistency has a large impact on the perceived quality of a video, while small details can be masked by motion.
Comparing super-resolved stills instead of videos can therefore result in drastically different quality ratings as shown by \citeauthor{lebreton_doessuperresolutionsurvive_2026} \cite{lebreton_doessuperresolutionsurvive_2026}, making it necessary to treat video super-resolution separately.
Table \ref{tab:vsr_datasets} shows an overview of available datasets.

VSR-QAD \cite{zhou_databasemodelvisual_2024} is an early and large VSR dataset using 113 manually selected high-quality 1080p videos from YouTube as sources.
It uses three upscaling factors of 2$\times$, 4$\times$ and 8$\times$ with the downscaling method randomly chosen from either nearest-neighbor, bilinear or bicubic.
No compression or other degradation is applied, besides \textit{weak} Gaussian noise ($Std < 2$ for a value range of [0-255]).
Five image and five video super-resolution methods are applied, with bicubic serving as a baseline, mostly focusing on early architectures (pre-2021).
The subjective ratings are collected per source using pair-comparison followed by an ACR test with a reduced set of anchors across sources to receive absolute scores.
More recently, \citeauthor{molodetskikh_aim2024challenge_2025} \cite{molodetskikh_aim2024challenge_2025} hosted the AIM Challenge on VSR Quality Assessment,
introducing a dataset generated from ten source videos that were downscaled by $2\times$ and $4\times$ and compressed using several codecs (H.264, H.265, and AV1) at various quality levels.
The resulting videos were upscaled using seven models and ranked by pair-comparisons collected via crowdsourcing.
\citeauthor{borisov_vsrqadvideosuperresolution_2026} \cite{borisov_vsrqadvideosuperresolution_2026} presented a dataset which also uses $2\times$ and $4\times$ scaling combined with H.264, H.265 and AV1 compression on 20 sources.
The degraded videos were upscaled to 1080p using eleven VSR methods and rated per source using pair-comparisons and crowdsourcing.
The results for the large set of tested metrics indicated weak overall performance, with Spearman correlation coefficients below 0.68 compared to 0.84 for a compression-only set with the same sources, highlighting the different requirements for super-resolution quality assessment.
The dataset by \citeauthor{lebreton_doessuperresolutionsurvive_2026} \cite{lebreton_doessuperresolutionsurvive_2026} explores whether potential improvements from super-resolved videos have an impact after compressing the video. 
They use four different methods (Lanczos, Real-ESRGAN, RVRT, DiffBIR) and only apply compression (HEVC) after upscaling to assess how several quality models perform for such a pipeline, finding that none predict SR quality sufficiently well, with PieAPP outperforming others for within-sequence comparisons.

\section{Subjective Studies}

The previous section has shown that while conventional VSR methods have been evaluated in various subjective studies, none included diffusion-based video methods (LS2N-IPI-SR includes one diffusion-based ISR method, DiffBIR) or resolutions over 1080p.
To address these gaps, we created two subjective video quality datasets, focusing on different aspects.
The datasets are designed to allow for a more generalized evaluation of existing quality models and aid future research into improved approaches.
AVT-VSR-1 focuses on higher resolutions with 2160p as output resolution, a varied degradation scheme and diffusion-based VSR methods.
AVT-VSR-2 uses 1080p as output resolution, reduces the number of distortions and range of qualities to allow for more sources and VSR methods, while incorporating both widely used CNN- and transformer-based VSR methods in addition to several diffusion-based methods.
We created both 1080p and 2160p datasets, as they offer different benefits and drawbacks.
2160p can offer higher fidelity, whereas 1080p allows for larger batch sizes and less spatial tiling, which may improve overall VSR method performance.
The upscalers were run on resources provided by the UniRZ Ilmenau, mostly using NVIDIA A100 40GB GPUs.
A major factor, especially for diffusion-based methods, is the amount of VRAM used by each model, which limits the number of frames that can be processed simultaneously.
All models were manually optimized to fit the hardware constraints, which can lead to different conditions for each upscaler.
This section will cover the design process, including source selection, degradation scheme, and selection of the upscaling methods.

\subsection{AVT-VSR-1}

\begin{figure}
    \centering
    \raisebox{-0.6\height}{\includegraphics[width=0.52\linewidth]{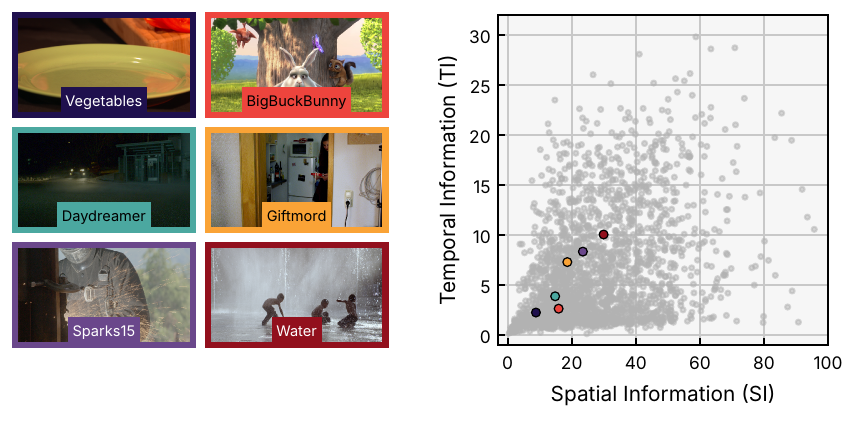}}%
    \hfill
    \raisebox{-0.5\height}{\includegraphics[width=0.47\linewidth]{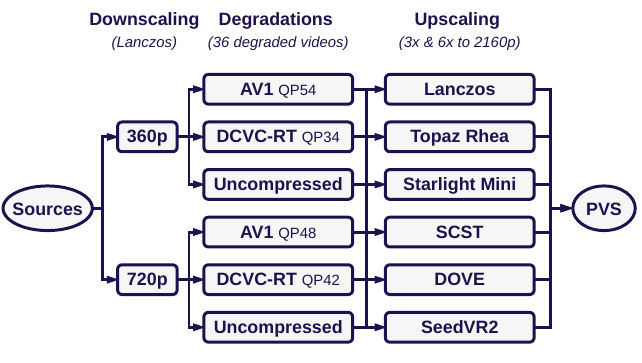}}
    \Description{
    The six sample images show cut tomatoes (Vegetables), an animated bunny (BigBuckBunny), a car arriving (Daydreamer), a woman entering a room (Giftmord), a welding scene (Sparks15) and children playing with water (Water). The SI/TI plot shows the six sources having between low and medium high spatial and temporal information compared to a large set of sources. The processing pipeline shows that each source is downscaled to 360p or 720p. 360p is compressed with AV1 (QP54), DCVC-RT (QP34) and kept uncompressed. Similarly the 720p versions are compressed with QP48 for AV1, QP42 for DCVC-RT and also kept uncompressed. All resulting videos are upscaled back to 2160p using Lanczos, Topaz Rhea, Starlight Mini, SCST, DOVE and SeedVR2.
    }
    \caption{AVT-VSR-1: Spatial and temporal information of the large source pool compared to the manually selected 6 source videos (processed at 1080p to keep the results comparable). Right side shows the overall processing pipeline for the dataset.}
    \label{fig:avt-vsr-1_siti}
\end{figure}

For AVT-VSR-1 a selection of six 8-10s, 4K/UHD-1, 60\,fps source clips was used from the publicly available AVT-VQDB-UHD-1 \cite{ramachandrarao_avtvqdbuhd1largescale_2019} dataset.
Figure \ref{fig:avt-vsr-1_siti} shows the selected sources as well as the overall processing pipeline.
The six 2160p sources are downscaled to 360p and 720p and then preprocessed.
To cover a range of different source distortions, two different encoding types were applied.
First, AV1 (libaom-av1, cpu-used 4) encoding serves as the conventional video codec baseline, as it is widely adopted.
Second, DCVC-RT (Commit: 9b7acf7)~\cite{jia_practicalrealtimeneural_2025} is included as a recent neural video codec to evaluate whether neural-based compression influences upscaling performance.
The constant quality parameters were selected for both codecs to provide two different levels of source distortions with visible coding artifacts at 360p and 720p, while maintaining comparable quality between them.
As a high-quality baseline, the sources were directly upscaled from 360p and 720p to 4K/UHD-1 ($6\times$ \& $3\times$) without compression artifacts to assess the performance of the models on undistorted low-resolution videos.

\begin{figure}
    \includegraphics[width=\linewidth]{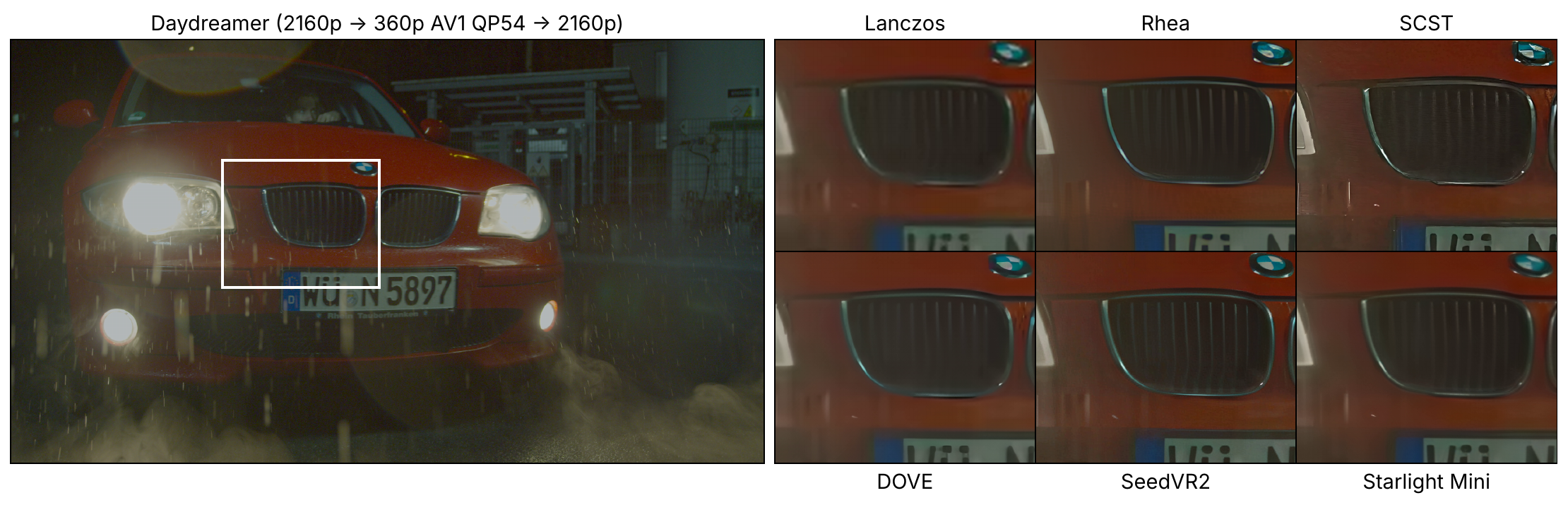}
    \includegraphics[width=\linewidth]{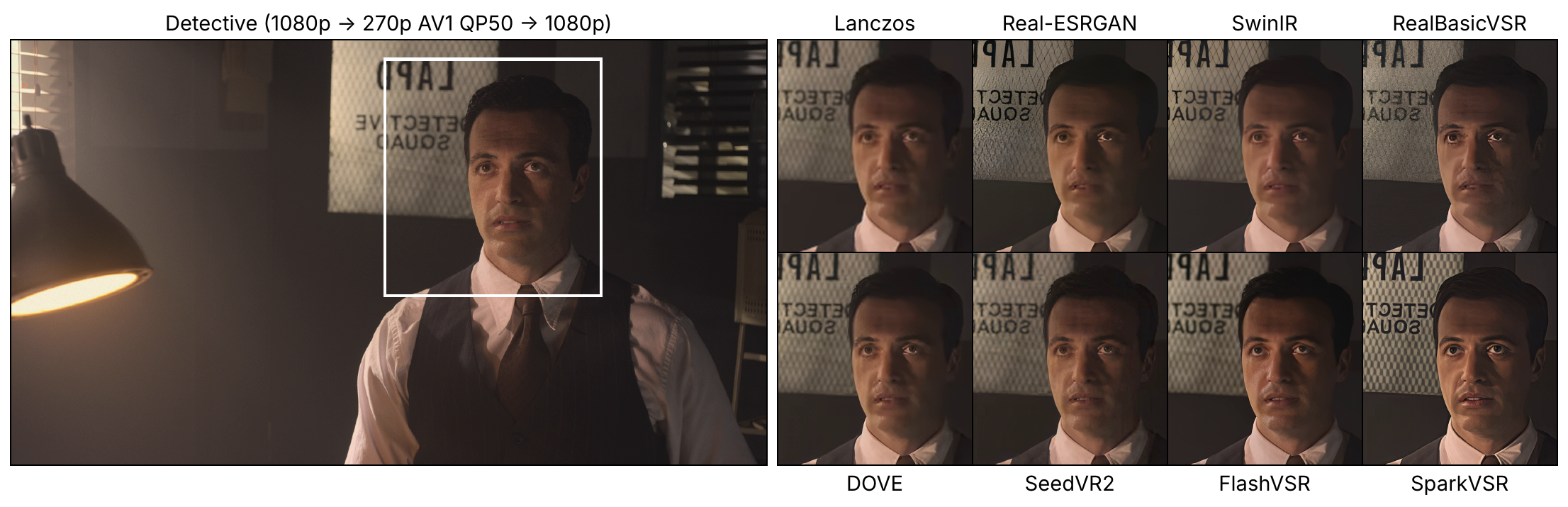}
    \Description{
    Two examples are shown together with crops form each upscaler. The first shows the Daydreamer sequence from AVT-VSR-1 and the second one shows Detective from AVT-VSR-2.
    }
    \caption{Selected examples from the AVT-VSR-1 dataset (top) and the AVT-VSR-2 dataset (bottom).}
    \label{fig:avt-vsr_examples} 
\end{figure}

\paragraph{Upscaling Methods}

After preprocessing, the 36 degraded videos are upscaled to 2160p using six upscaling methods.
An example of the results can be seen in Figure \ref{fig:avt-vsr_examples}.
Lanczos with $a=5$ serves as the conventional upscaling reference.
For VSR, three diffusion-based methods (SCST, DOVE and SeedVR2) were selected from the literature.
The first, SCST~\cite{shi_selfsupervisedcontrolnetspatiotemporal_2025}, uses a multi-step text-to-image model as prior (StableDiffusion v2.1).
Visually, SCST often produces overly sharpened results. 
Additionally, the results of this upscaler also show noticeable temporal consistency issues, likely due to its text-to-image base and comparatively low batch size due to VRAM constraints.
The model's higher visible noise can mask some encoding or upscaling deficiencies. 
However, in dark areas, it occasionally produces isolated white pixels that are very noticeable.
DOVE \cite{chen_doveefficientonestep_2025} is a one-step diffusion model which uses a text-to-video model as prior (CogVideoX).
This method is faster than SCST, the outputs are smoother (see Fig. \ref{fig:avt-vsr_examples}) and show strong temporal consistency due to a large batch size.
SeedVR2 \cite{wang_seedvr2onestepvideo_2026} uses progressive distillation followed by adversarial post-training (APT) to convert a 64-step teacher diffusion model, initialized from the pretrained SeedVR diffusion transformer \cite{wang_seedvrseedinginfinity_2025}, into a one-step generator (SeedVR2).
This approach enables faster operation despite its large parameter size compared to existing multi-step models, while maintaining or improving performance.
The results (see Fig. \ref{fig:avt-vsr_examples}) are slightly more detailed than DOVE and preserve smaller textures better. %
In addition to the open models, two commercially available upscaling methods by TopazLabs\footnote{\url{https://www.topazlabs.com/}} (V7.1.0) were tested.
Rhea is one of their latest methods, which builds upon their prior Proteus and Iris models and provides several parameters to guide the upscaling. %
The model generally produced the most stable results, though it also offered less potential for detail recovery compared to the diffusion-based models.
The second Topaz model is Starlight Mini, their first diffusion-based model, which can be run locally. 
As this model only allows upscaling of $2-4\times$, the 360p source videos were upscaled first to 540p using Lanczos before scaling them to 2160p.
The tested version of this model includes spatial alignment issues, which result in parts of the image being offset slightly. 
This is not noticeable without a reference, though the performance of full-reference models might be impacted by this discrepancy.
The results are temporally stable, but generally slightly less detailed than SeedVR2.
The specific settings used for each upscaler can be seen in Table \ref{tab:avt-vsr-1_upscaler_settings}.

\subsection{AVT-VSR-2}

The second dataset, AVT-VSR-2, aims to bridge the gap between existing datasets, which only include CNN and transformer-based methods, and AVT-VSR-1, which mainly includes diffusion-based methods.
Compared to AVT-VSR-1 this new dataset includes more sources, a mixture of conventional, diffusion and other deep-learning-based VSR methods and degradations that are closer in quality.

\paragraph{Source Selection}

\begin{figure}
    \centering
    \includegraphics[width=\linewidth]{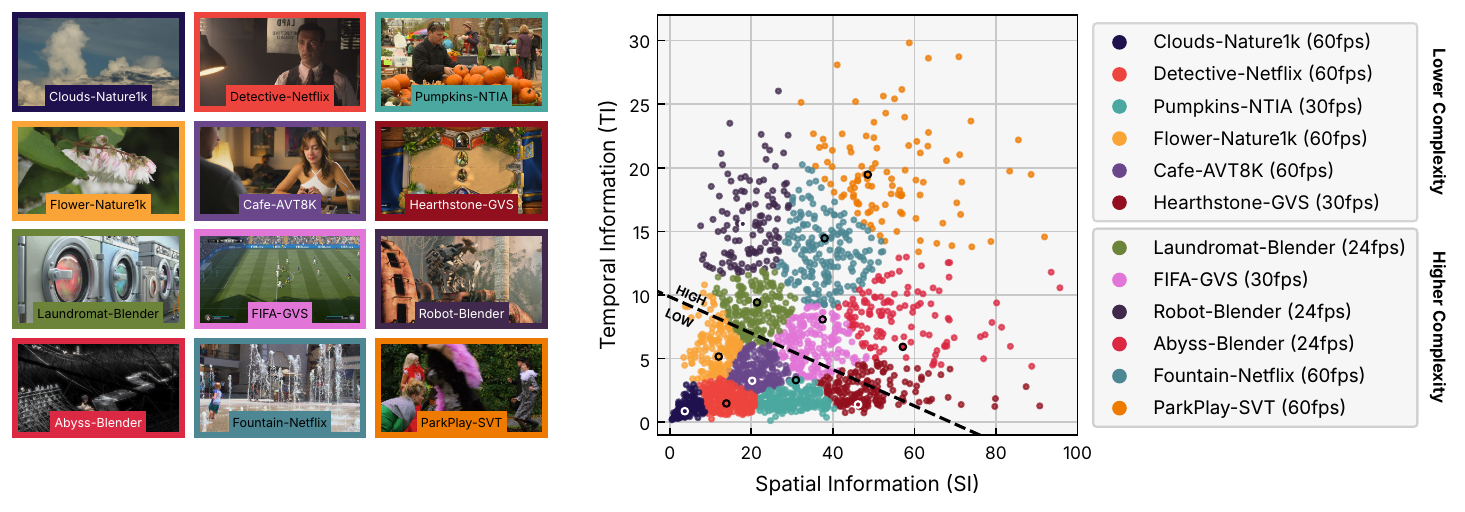}
    \Description{
    The left shows the sources from AVT-VSR-2. A video showing clouds (Clouds-Nature1k), a dimly lit man in a suite (Detective-Netflix), a man looking at pumpkins (Pumpkins-NTIA), a blooming tree (Flower-Nature1k), a woman playing a board game (Cafe-AVT8K), the video game hearthstone (Hearthstone-GVS), an animated washing machine (Laundromat-Blender), a football video game (FIFA-GVS), an animated robot (Robot-Blender), two characters running across an abstract bridge (Abyss-Blender), a small child playing with fountains (Fountain-Netflix), and dressed actors running through a park (ParkPlay-SVT). The right again shows a SI/TI plot with each source selected from equally distributed clusters.
    }
    \caption{AVT-VSR-2: Spatial and temporal information of the large source pool split into twelve clusters, with the selected videos from each cluster being highlighted. For analysis the sources are split into lower and higher complexity groups.}
    \label{fig:avt-vsr-2_siti}
\end{figure}

The sources were selected from a large pool of different datasets and movies with permissive licenses for research.
The spatial and temporal information (SI/TI) was calculated using the VQEG SITI tools\footnote{\url{https://github.com/VQEG/siti-tools}}.
The calculations are standardized and described in ITU Rec. P.910~\cite{itu-t_p910subjectivevideo_2023}.
The sources are then divided into 12 clusters using K-means.
To achieve a roughly equal distribution of clusters, the square root of each value scaled by its median was used, resulting in cluster sizes between 117 and 234 videos.
From each cluster a set of videos was selected as candidates.
From these candidates one video was manually selected per cluster, focusing on including a range of different types of content, such as natural scenes, animation, and gaming.
This selection approach was adapted from the one used for LEHA-CVQAD~\cite{gushchin_lehacvqaddatasetenable_2025} and ensures a realistic and diverse set of videos.
It leads to a range of source complexities while minimizing the risk of extreme outliers disproportionately affecting the results.
The sources are shown in Figure \ref{fig:avt-vsr-2_siti} and include a range of different framerates between 24 and 60 fps.
Limiting the selection to one specific framerate would severely limit the range of source content.
Therefore, multiple framerates were included.
To avoid issues due to fractional resampling, only framerates that can be shown by a 120~Hz display using frame duplication (24, 30 and 60~fps) were included.
The \textit{ParkPlay-SVT} sequence was therefore sped up from 50 to 60 fps, which is barely noticeable as it is a slow motion video.
All sources were cut to a length of 4s without any scene transitions, which is at the lower end of typical short-form video quality testing.
\citeauthor{pinson_its4svideoquality_2018} \cite{pinson_its4svideoquality_2018} used 4s videos in their ACR test, finding no negative effect from using shorter videos.
Using short videos, especially for NR applications, has both practical and conceptual benefits.
Shorter videos avoid creating ambiguity in ratings, due to scene transitions or content changes, which make rating the videos more difficult and the results harder to interpret.
Furthermore, this allows including more PVS in one test session without fatiguing the viewers, and makes it easier to use them for model training and validation due to the reduced size and processing demands, while still allowing temporal effects to affect the resulting ratings.
The resolution for all sources is 1920$\times$1080 pixels, 8 bit with 4:2:0 subsampling.
A portion of the source videos used a higher resolution and were downsampled to 1080p, further reducing any defects or noise and ensuring pristine source videos.
While higher resolutions, such as 2160p used in AVT-VSR-1, can include more detail, the added processing requirements and file size also make it more difficult to integrate as an evaluation set for future quality models.

\paragraph{Encoding Settings}

\begin{figure}
    \centering
     \raisebox{-0.55\height}{\includegraphics[width=0.58\linewidth]{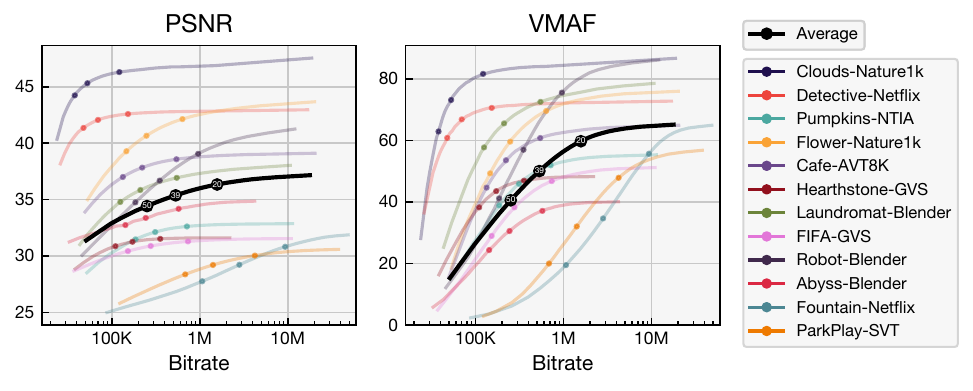}}
     \raisebox{-0.5\height}{\includegraphics[width=0.41\linewidth]{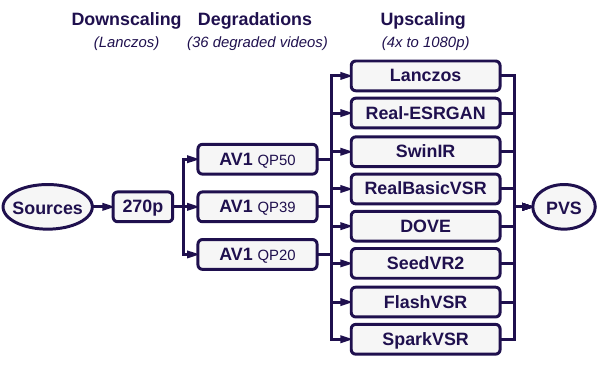}}
     \Description{
     The left shows PSNR and VMAF plotted against bitrate. Each source is plotted with a line going through the whole quality range. The selected QP values are highlighted and show that they have different PSNR/VMAF values compared to each other, but are all roughly at similar points in each respective curve. The right shows the processing pipeline, with all sources being downscaled to 270p, then compressed using AV1 with QP50, QP39 and QP20 and then upscaled using Lanczos, Real-ESRGAN, SwinIR, RealBasicVSR, DOVE, SeedVR2, FlashVSR and SparkVSR.
     }
    \caption{AVT-VSR-2: Source videos downscaled and encoded using libaom-av1 with cpu-used 2 at 270p and QP values between 0 and 63. Selected QP Values (QP 20, 39 and 50) are highlighted for each source and the average results. The right side shows the overall processing pipeline.}
    \label{fig:avt-vsr-2_selected_qps}
\end{figure}

The selected sources are downscaled to $480\times270$ pixels, to allow for an upscaling factor of $4\times$.
While previous datasets have used different scale factors ($2/4/8\times$ in VSR-QAD,  $2/4\times$ for MSU-VSRQAD / AIM-24-VSR, $2\times$ for LS2N-IPI-SR and $3/6\times$ by AVT-VSR-1), this test focuses on the factor that is the most common in optimization and testing~\cite{chen_doveefficientonestep_2025, wang_seedvr2onestepvideo_2026}.
Besides scaling, the sources are compressed using AV1 (libaom-av1, cpu-used 2).
Three QP values (20, 39, 50) were manually selected and applied to each of the twelve sources.
The low QP value (highest quality) was chosen to represent a typical high-quality encoding without entering the region of diminishing returns.
Compared to the uncompressed 270p version, this should only show small visual degradations.
Conversely, the high QP value is intended to represent a realistic low quality encoding without including extremely low qualities, which could negatively impact the precision of the rating scale.
A third quality was selected manually in between these based on a similar visual distance between the high and low quality versions.
Figure \ref{fig:avt-vsr-2_selected_qps} shows the results of this selection process, with the average being highlighted.
Overall, this approach should lead to a smaller range of qualities compared to AVT-VSR-1, ensuring more overlap between the upscaled results of a source sequence, while avoiding overloading the test with too similar encodings barely influencing the upscaling result.

\paragraph{Upscaling Methods}\label{sec:avt-vsr-2_upscaling_methods_selection}

Eight different upscaling methods were used in this study.
Lanczos scaling serves as the baseline conventional method.
None of the previously mentioned existing VSR studies include both diffusion and common non-diffusion-based \textit{video} super-resolution methods.
To bridge this gap, both categories are included here with a slight focus on the former.
For non-diffusion-based methods the image-based ones have consistently outperformed dedicated video super-resolution models in subjective comparisons (SwinIR in ICME 2025 Track 2 \cite{naderi_icme2025grand_2025} \& MSU-VSRQAD \cite{borisov_vsrqadvideosuperresolution_2026} with RealESRGAN performing the best out of the $4\times$ models in AIM-24-VSR \cite{molodetskikh_aim2024challenge_2025}).
For SwinIR, the \textit{large} variant trained for \textit{real\_sr} (\textit{real-world} distortions) was used, and for RealESRGAN the \textit{RealESRGAN\_x4plus} model.
RealBasicVSR was included as a typical non-diffusion-based VSR method, trained for real-world distortions such as compression.
For the diffusion-based methods, the two best-performing open methods from the AVT-VSR-1 study were included again, DOVE and SeedVR2.
To expand the test, two more recent methods were included.
The first is FlashVSR, which focuses on performance and speed improvements compared to SeedVR2.
The second one is SparkVSR, which uses a VSR model similar to DOVE as baseline but additionally includes flexibly placed reference frames.
The authors recommend either using a commercial model (Nano-Banana-Pro) through an API or PiSA-SR \cite{sun_pixellevelsemanticleveladjustable_2025} running locally.
The latter was used to ensure reproducibility.
The settings used for each upscaler are shown in Table \ref{tab:avt-vsr-2_upscaler_settings}.

Figure \ref{fig:avt-vsr_examples} shows examples comparing the results from all the tested upscalers as well as the original source sequence.
The \textit{Detective} sequence shows the inherent ambiguity of low-resolution content, especially without context from a longer sequence.
Both ISR methods (RealESRGAN and SwinIR) introduce a focus shift towards the door behind the detective, which does not match the original.
DOVE and especially RealBasicVSR introduce some unnatural high-frequency components, likely mistaking compression artifacts for source information.
SparkVSR removes all out-of-focus blur while rendering the whole scene in a cartoonish look, which only happens for this sequence in our dataset.
SeedVR2 comes closest to recreating the original, while arguably improving on it, at least for this frame.

\subsection{Experimental Procedure}

To gather subjective ratings for the processed videos, two separate tests were conducted in a controlled lab environment. 
An Asus XG43UQ UHD Monitor (43 inch) was used to display the videos.
For AVT-VSR-2 the framerate was set to 120 fps to display the 24, 30, and 60 fps videos without introducing interpolation artifacts.
The viewing distance was fixed to 3H for 1080p and 1.5H for 2160p, following BT.500~\cite{itu-r_bt50015methodologiessubjective_2023}.
The participants, students and employees from TU Ilmenau, were paid for their participation.
Each rated the full set of 222 and 300 PVS respectively, in one session, with testing usually taking between 45 and 60 minutes.
To account for the large number of videos, a short mandatory break was scheduled after half of the session.
The 5-point absolute category rating (ACR) method was applied, with users rating each stimulus separately on a scale of 1-5 (bad, poor, fair, good, excellent)~\cite{itu-t_p910subjectivevideo_2023}.
The test was conducted using AVRateNG\footnote{\url{https://github.com/Telecommunication-Telemedia-Assessment/avrateNG}} \cite{goring_avratevoyageropen_2021}.
The video order was randomized to avoid biases due to user adjustment.

For AVT-VSR-1 there were 32 participants with an average inter-user PLCC of 0.83.
To ensure the reliability of the participants, the outlier detection recommended in ITU-T P.910 \cite{itu-t_p910subjectivevideo_2023} was applied.
The Pearson correlation coefficient was calculated between each subject's ratings and the mean opinion score (MOS), discarding participants with a $PLCC < 0.70$ and recalculating the MOS after each removal.
Based on this, four out of the 32 participants were rejected.
AVT-VSR-2 proved to be a more divisive dataset, highlighted by a lower inter-user PLCC of 0.73.
This is likely due to the smaller range of presented quality levels.
To still reach the same average per-PVS confidence intervals as typical lab-based subjective tests ($\Delta S_{CI}$ of 0.5 \cite{pinson_confidenceintervalssubjective_2020}) the pool of participants was increased to 41 and the outlier threshold was set to $PLCC < 0.55$, discarding 3 out of 41 users.
The thresholds for both datasets are lower than the recommended one in P.910 (0.75) to account for a larger rating variance and avoid rejecting valid participants.
An outlier detection should only remove participants whose results likely do not reflect their genuine opinion, e.g. those who did not sufficiently understand the task, got fatigued during the test, or intentionally gave incorrect answers.
It should avoid excluding participants solely due to differences in taste, as this could result in an overly sanitized dataset.
The following analysis is based on the 28 and 38 valid participants for each test, respectively.

\begin{figure}
  \centering
  \begin{minipage}[b]{0.5\linewidth}
    \centering
    \includegraphics[height=0.17\paperwidth]{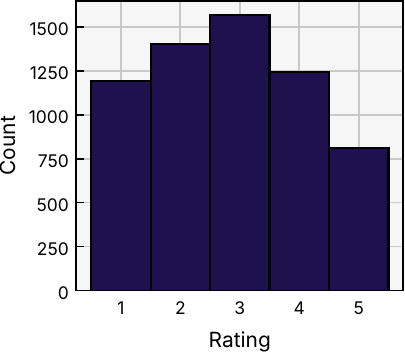}
    \includegraphics[height=0.17\paperwidth]{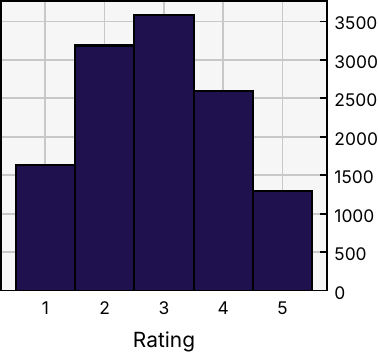}
  \end{minipage}
  \begin{minipage}[b]{0.48\linewidth}
    \centering
    \includegraphics[height=0.17\paperwidth]{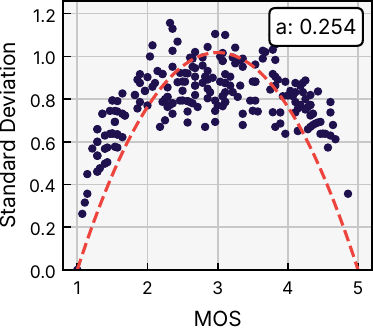}
    \includegraphics[height=0.17\paperwidth]{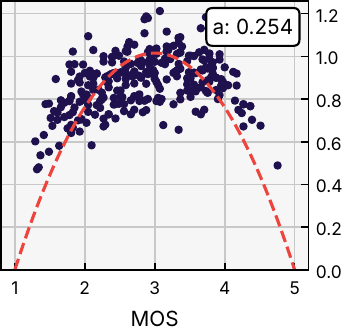}
  \end{minipage}
  \Description{
  The left shows the rating distribution (Count vs Rating [1-5]) and the right the Standard Deviation plotted against the MOS.
  }
    \caption{Rating Distribution and SOS \cite{hossfeld_sosmosnot_2011} Analysis for AVT-VSR-1 (left) and AVT-VSR-2 (right).}
    \label{fig:avt-vsr_sos_and_rating_distribution}
\end{figure}

Figure \ref{fig:avt-vsr_sos_and_rating_distribution} (left) shows the overall distribution of raw ratings for each test.
Both show an approximately normal distribution with AVT-VSR-1 having a slight tendency towards lower ratings.
PVS in AVT-VSR-2 received fewer low and high ratings compared to AVT-VSR-1, again showing the smaller range of qualities.
We furthermore conducted an SOS~\cite{hossfeld_sosmosnot_2011} analysis (see Fig. \ref{fig:avt-vsr_sos_and_rating_distribution}, right), and an $a$ value of 0.254 was estimated for both, which is within the range of similar tests, as e.g. shown in \cite{rao_largescaleevaluationsubject_2025}.

\section{Subjective Results}

This section covers the subjective results from both studies, through the aggregated MOS.
It is important to note that the focus of the tests was not on benchmarking different upscalers, but rather on creating a set of realistic upscaling performances with different characteristics. 
Therefore, the comparative results should not be used as a definitive comparison between methods beyond the specific configurations used in this test.

\subsection{AVT-VSR-1}

\begin{figure}
    \centering
    \includegraphics[width=0.8\linewidth]{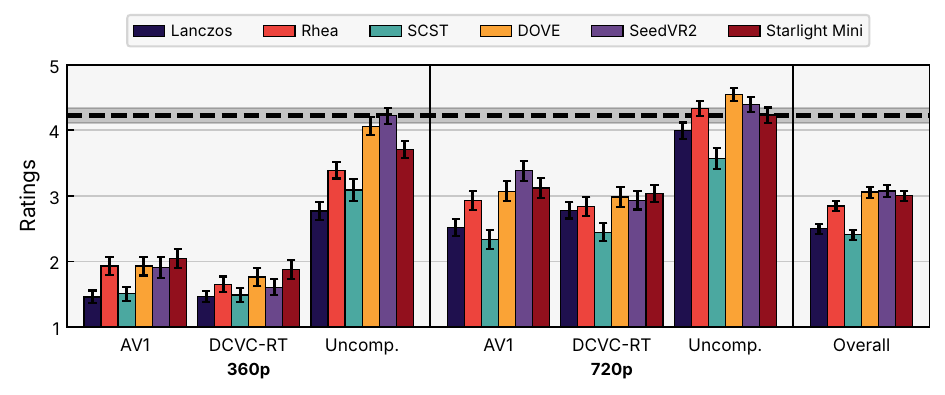}
    \Description{
    The plot shows the mean ratings split per upscaler and per degradation. From left to right it first shows AV1, DCVC-RT and uncompressed for 360p, the for 720p and finally the overall average ratings.
    }
    \caption{AVT-VSR-1: Overall results and results per codec / setting with 95\% CI. The dashed line shows the results for the original sequences.}
    \label{fig:avt-vsr-1_method_comparison}
\end{figure}

\begin{figure}
    \centering
    \includegraphics[width=0.8\linewidth]{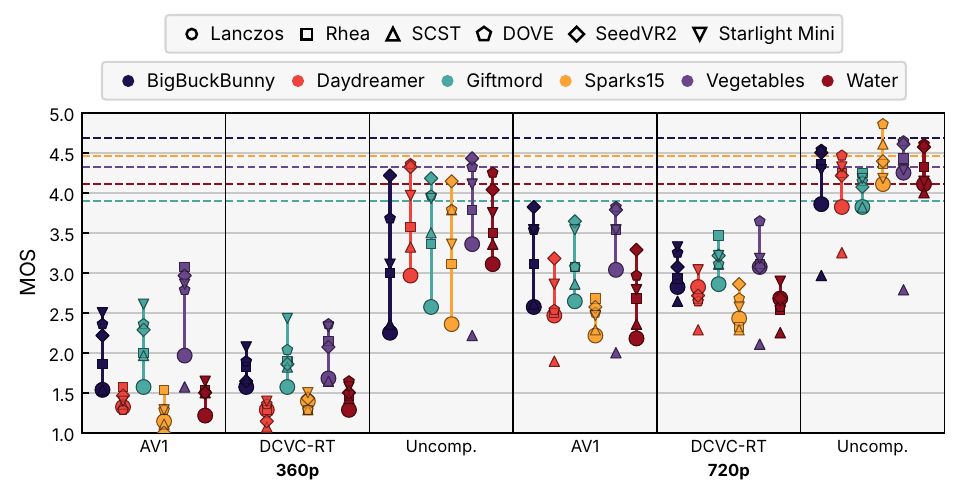}
    \Description{
    The plot shows the improvements of the upscalers over the MOS of Lanczos split by resolution and degradation. Noticeable are cases, especially for 720p, where versions of SCST are rated below Lanczos.
    }
    \caption{AVT-VSR-1: Results of the upsampling methods per degraded video, with the best improvements over the baseline (Lanczos) highlighted. The dashed lines show the MOS for the original source files.}
    \label{fig:vsr_method_comparison_per_source}
\end{figure}

Figure \ref{fig:avt-vsr-1_method_comparison} shows the results for each method in AVT-VSR-1, averaged over all source video sequences.
The MOS for the unaltered UHD-1 source videos is shown as a dashed line.
SeedVR2, DOVE, and Starlight Mini demonstrate the best overall upscaling performance, with none of the three significantly outperforming the others across all the tested settings.
SCST performs the worst out of the tested methods, with better performance for lower quality source videos than higher quality ones. 
This might be due to the higher amount of noise masking artifacts at the lower quality levels.
As expected, all models perform better on uncompressed low-resolution videos, with SeedVR2 even achieving comparable results to the source videos when upscaling from 360p.
The rating increase from Lanczos to the three best upscaled variants is noticeably higher for AV1 than for DCVC-RT. 
Figure \ref{fig:vsr_method_comparison_per_source} shows the rating changes for each of the 36 degraded videos with the improvements over the Lanczos versions being highlighted.
For the higher temporal complexity sequences (\textit{Water}, \textit{Sparks15}, \textit{Daydreamer}) at 360p, the different VSR methods only achieved minor improvements of less than 0.5 for both AV1 and DCVC-RT.
For the less temporally complex sequences (\textit{BigBuckBunny}, \textit{Giftmord}, \textit{Vegetables}), there are more considerable improvements with an increase of more than 1.0 for the AV1 encodings and a lesser increase for DCVC-RT, mirroring the overall results.
This trend continues for the compressed videos at 720p, with the upscaled AV1 sequences showing much greater improvements.
The largest improvements are for the uncompressed videos, with multiple methods matching or surpassing the perceived quality of the original UHD-1 sequences from 720p, with the results for 360p sources only being slightly lower.
It is of note here that for some sequences (e.g., \textit{Water}, \textit{Giftmord}, and \textit{Vegetables}), there is no substantial rating difference between the uncompressed 720p Lanczos scaled versions and the originals, which is likely due to the ratings being compressed from the large range of qualities in this test.
he difference in increased performance for AV1 and DCVC-RT could either be due to the methods typically being trained on conventionally compressed source material or due to different information being preserved in typical conventional codecs, though this is difficult to assess without testing more encoding types.

\subsection{AVT-VSR-2}

\begin{figure}
    \centering
    \includegraphics[width=0.7\linewidth]{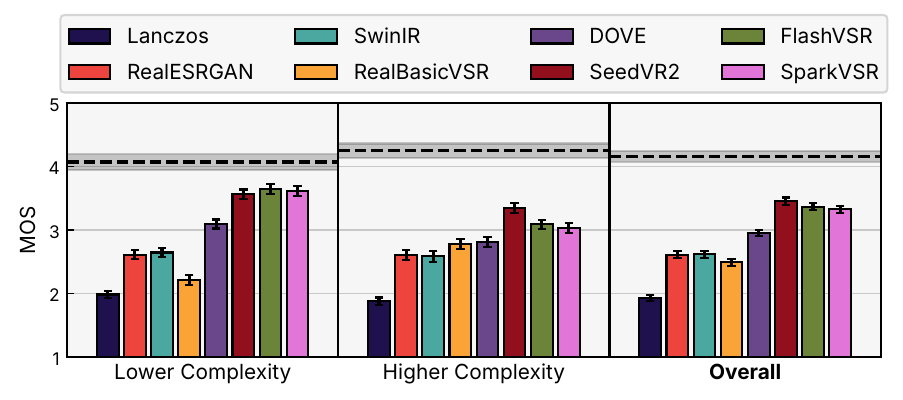}
    \Description{
    The MOS results, split (from left to right) into lower complexity, higher complexity and overall results.
    }
    \caption{AVT-VSR-2: Overall subjective results for the tested upscalers with 95\% CI. The dashed line shows the results of the original source sequences. Results split into ``higher'' and ``lower'' complexity (see Fig. \ref{fig:avt-vsr-2_siti}).}
    \label{fig:avt-vsr-2_method_comparison}
\end{figure}

\begin{figure}
    \centering
    \includegraphics[width=0.7\linewidth]{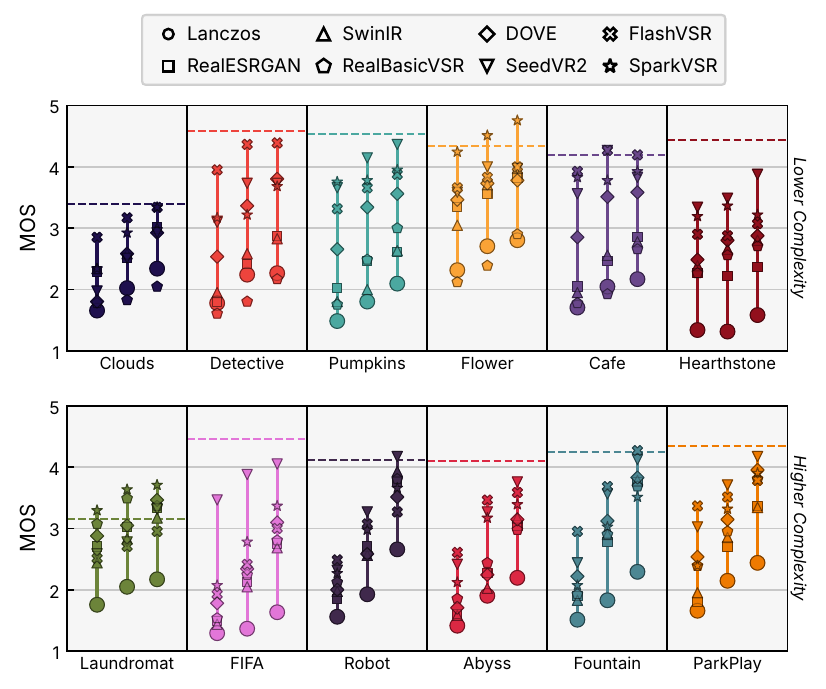}
    \Description{
    The plot shows the improvements of all VSR methods over Lanczos, split by source sequence. It shows noticeable overlap between the three degradation levels, so an overall worse performing upscaler on a higher quality source can outperform a better model on a more degraded source.
    }
    \caption[]{AVT-VSR-2: MOS for each source video (with the three degradation levels ordered from left to right). The dashed line shows the MOS of the unaltered source sequence.}
    \label{fig:avt-vsr-2_mos_scatter_per_source_file}
\end{figure}

Figure \ref{fig:avt-vsr-2_method_comparison} again shows the overall results by upscaling method with 95\% confidence intervals.
As expected the diffusion-based methods performed significantly better than the other methods, with DOVE trailing the three best performing methods SeedVR2, FlashVSR and SparkVSR. 
The image-based upscalers RealESRGAN and SwinIR outperform the video-based method RealBasicVSR, while all show a significant improvement over the baseline Lanczos.
To get a better understanding of these results the sources are split into \textit{higher} and \textit{lower} complexities (see Fig. \ref{fig:avt-vsr-2_siti}), which show considerably differing results depending on the upscaling method.
For the temporally less complex scenes, the inter-frame stability is typically more important, as viewers have more time to focus. 
This is reflected in a wider gap between the ISR methods and the diffusion-based VSR methods, with the latter inherently providing more consistency.
RealBasicVSR would be expected to perform better than the ISR methods for the same reason as well, however very noticeable artifacts in some low-complexity scenes (especially in uniform areas) lead to overall lower results.
For the higher complexity group, temporal masking plays a significant role in the results.
It is harder to focus on small errors in sequences with a lot of movement; therefore methods with strong detail recovery perform well, while the accuracy and consistency of the details are less important.
The temporal \textit{noise} of the ISR methods and the artifacts of RealBasicVSR are much less noticeable, which closes the gap between diffusion-based and the other deep-learning-based SR methods.
Meanwhile, SeedVR2 performs significantly better than the rest of the methods for this group. %

Figure \ref{fig:avt-vsr-2_mos_scatter_per_source_file} shows the results split by source video, with the improvement over the Lanczos baseline results highlighted.
The improvements through the upscalers are, in most cases, a lot greater than the differences from the encoding quality levels.
As intended this leads to a lot more overlap between the different quality levels compared to AVT-VSR-1.
Notable are the results for \textit{Clouds}, where even the unaltered source sequence only receives a MOS of 3.5, which is due to the sequence overall lacking fine details that could be enhanced.
\textit{Laundromat} is a stylized animated scene, which also contains little detail, but more movement.
This leads to the source receiving low results overall, while SparkVSR, which tends to add more detail than the other upscalers, gets rated higher. 
For \textit{FIFA} there is a large discrepancy between SeedVR2 and the other upscalers.
These results mostly stem from this sequence containing some text elements, which are handled particularly well by SeedVR2.
This difference is still visible to a lesser extent in the second sequence containing text, \textit{Hearthstone}, due to the text being larger.
The sequences containing faces (\textit{Detective}, \textit{Pumpkins}, \textit{Cafe}, \textit{ParkPlay}) generally show quite large improvements, while animated scenes (\textit{Robot}, \textit{Abyss}, \textit{Laundromat}) show smaller ones.
Overall the results show that the performance of the different upscalers is very dependent on the source content and input quality.

\section{Instrumental Quality Assessment}

A large range of full- and no-reference quality models are applied to both new datasets.
\textit{VQTools}\footnote{\url{https://github.com/benjaminherb/VQTools}}, a unified wrapper allowing for easier reproducibility, was developed to get the model predictions.
None of the models are designed or trained to evaluate upscaling methods; however, some of them are already used for this purpose (see Tab. \ref{tab:upscaling_methods}).
Therefore it is important to assess how well the VQA models align with human perception and thereby verify whether we can rely on them for assessing VSR methods. 
The IQA models were adapted to videos by averaging the scores sampled at two frames per second as a practical compromise between coverage and computation time.

The quality models are mainly evaluated using SROCC (overall and within-sequence), to focus on the ability of measures to rank the results without penalizing non-linear relationships.
The overall results measure the ability of a metric to estimate quality across all source sequences, taking the quality difference between source sequences into account.
The within-sequence measure meanwhile assesses a model's ability to differentiate quality levels only for all processed videos of a given source sequence.
The sequence correlation coefficients are averaged using the Fisher z-transformation \cite{corey_averagingcorrelationsexpected_1998} to reduce the influence of the non-linearity of correlation coefficients.
This is also used for other instances where correlation coefficients are averaged in this work.
VSR methods are often evaluated for each source separately, so this will be a major focus in the following analysis.
To further investigate how well a quality model can rank different upscaled versions, we also report (inspired by \cite{lebreton_doessuperresolutionsurvive_2026}) the percentage of correct classification (C0) as defined by \citeauthor{krasula_accuracyobjectiveimage_2016} \cite{krasula_accuracyobjectiveimage_2016}.
Here only video pairs with statistically different MOS values (calculated through ANOVA together with Tukey's honestly significant difference \cite{tukey_comparingindividualmeans_1949}) are compared to evaluate whether metrics accurately rank them. 
The correct classifications are applied within-sequence as well as within-degraded, where it only considers significantly different versions of one ``degraded'' (downscaled and compressed) input video.
This is used instead of SROCC here, as upscaled variants of the same degraded video only span a small number of values with a limited range of qualities, resulting in unstable SROCC results.
The difference between within-degraded and within-sequence should be small, with the former being less influenced by the range of chosen encoding qualities.
If there are large discrepancies between the two it may point towards a metric failing to accurately estimate the quality difference for different versions of the same upscaler.
The values are shown in Figures \ref{fig:avt-vsr-1_winged} \& \ref{fig:avt-vsr-2_winged} in the \textit{Results} block.
To allow for an intuitive comparison we further calculated the C0 and SROCC results for a group of 5 participants compared to the rest in each dataset, averaged across 100 random combinations of participants.
This is not a ceiling but rather acts as a reference and allows for better comparison between the two sets even though they use different methods and quality ranges.
$n=5$ was chosen heuristically as it is small enough to still calculate a confident groundtruth MOS, while large enough to allow for some discriminability beyond full MOS steps (0.2 MOS resolution).

While correlation coefficients give a good indication of performance, they can also hide important aspects of a metric's behavior.
Therefore two additional performance indicators are introduced.
The \textit{Correlation Difference} block shows the average correlation coefficient difference when removing each upscaler from the overall set (here compared to the within-sequence result). 
A large positive number points towards a failure to integrate a given method, while a negative value might suggest that a metric overly relies on the method for its performance. 
Whether that makes the predictor usable depends on the application, however the correlation difference at least gives insight into why correlation coefficients are low.
A reliable metric should not show large outliers in any direction.
Correlation coefficient differences can stem from unbiased deviations or from a systematic over- or underprediction of a given method.
For the evaluation of different upscalers the second one is especially important to avoid.
To visualize this the right side in Figures \ref{fig:avt-vsr-1_winged} \& \ref{fig:avt-vsr-2_winged} shows the average prediction difference for each upscaler and metric.
Each metric's results are mapped per source to the MOS, using cubic mapping, and the difference (error) compared to the MOS is averaged across the PVS of each method.
The result can then be used to assess whether a predictor systematically over- or underpredicts the videos of a given upscaler compared to the other upscalers in the test.

To summarize: an optimal visual quality model should, besides high correlation coefficients and high correct-classification rates, show minimal biases and no extreme correlation coefficient changes between the tested methods.
Both values are always to be seen in relation to the specific set of methods used in a given test.

\subsection{AVT-VSR-1}\label{sec:avt-vsr-1_intrumental}

\begin{figure}
    \centering
    \includegraphics[height=0.82\linewidth]{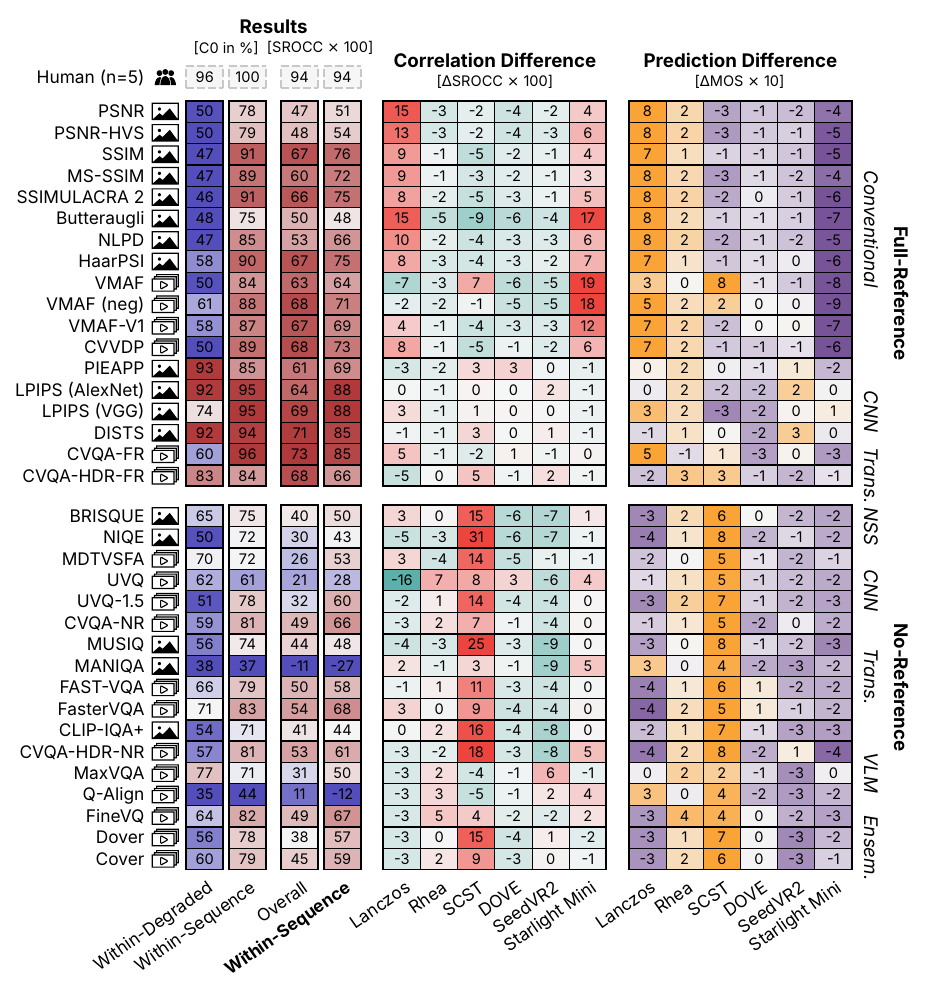}
    \Description{
    The figures shows a colored table, splitting the tested quality models into categories. Full-reference splits further into conventional, CNN and Transformer models, while No-Reference splits into natural scene statistics, CNN, Transformers, vision language models and ensembles. The cells are colored to highlight the trends.
    }
    \caption{Results for the AVT-VSR-1 dataset. Left column shows the overall SROCC results and within-sequence averaged across the six source sequences.
    Percentage of correct classification (C0)~\cite{krasula_accuracyobjectiveimage_2016} is calculated for significantly different PVS within-sequence (6) and within-degraded (36).
    Central column shows the within-sequence SROCC difference when removing a given upscaler from the set compared to the within-sequence SROCC result. 
    Large deviations point towards a metric failing to integrate the results of an upscaler.
    The right column shows the mean difference comparing the prediction and MOS per upscaler. 
    A higher value means a metric typically overpredicts the results of an upscaler.}
    \label{fig:avt-vsr-1_winged}
\end{figure}

The performance of the tested quality models is analyzed using the structure introduced in the previous section.

For overall results of AVT-VSR-1, the CNN-based FR models (CVQA-FR, DISTS) outperform the other models, though with a relatively low SROCC below 0.74.
Multiple other conventional FR models only perform slightly worse.
However, none of the NR models perform well in this test, with FasterVQA and CVQA-HDR-NR achieving the highest SROCCs of 0.54 and 0.53.
The tested models fall far below the 0.94 SROCC of five human raters as they fail to accurately assess the relative quality between the six tested source sequences.
This is very relevant for achieving constant quality across sequences, such as a long-form video with scene transitions, but less so for comparing the overall performance of VSR methods, as differences would mostly cancel out.

For within-sequence comparisons, Figure \ref{fig:avt-vsr-1_winged} (right) shows a clear trend with FR models generally overpredicting the Lanczos results and NR models typically underpredicting them.
LPIPS (Alex and VGG) shows the highest SROCC of 0.88, with CVQA-FR and DISTS achieving comparable results.
The CNN-based models (LPIPS, DISTS, CVQA-FR) outperform the conventional models by a larger margin here, likely because they are more invariant to slight texture changes introduced by the upscaling methods.
FR models that operate on the full resolution in pixel space, such as PSNR, SSIM, and especially Butteraugli and all VMAF variants, show performance degradation due to the minor spatial inconsistencies introduced by Starlight Mini, leading to the quality getting underpredicted ($\Delta$MOS between -0.4 and -0.9).
Also, the oversharpening of SCST gets overpredicted by VMAF, with its NEG variant successfully reducing this effect from +0.8 to +0.2 MOS. %
Even though CNN-based FR models reach the highest SROCC for within-sequence comparisons, they still show biases depending on the VSR method (between 0.4 and 0.8 $\Delta$MOS) making them unreliable for model evaluation.
The within-degraded C0 results, especially for many FR models, show large discrepancies compared to the within-sequence results.
Due to the large range of qualities and quality difference between the different upscaled versions (Fig. \ref{fig:avt-vsr-1_method_comparison}) a model can achieve relatively high correlation coefficients by accurately estimating the difference between degraded versions without being able to detect the (often smaller) quality differences between upscaled variants.
While SSIM and SSIMULACRA2 reach high C0 of 90\% within-sequence, both perform worse than randomly guessing when only comparing upscaled versions of the same degraded video ($C0 < 50\%$).
Of the FR models, the two CNN-based models DISTS and LPIPS (Alex) show the most balanced performance.

The performance of most NR models suffers for the outputs of SCST, showing high SROCC improvements when removing it from the test set, with especially NIQE, MUSIQ, CLIP-IQA+, Dover, UVQ-1.5 and CVQA-HDR-NR consistently overpredicting its quality ($\Delta$MOS between +0.7 and +0.8).
This highlights the importance of considering the effects of oversharpening during quality model development.
FasterVQA shows the highest mean SROCC of 0.68, with FineVQ and CVQA-NR achieving similar results.
CVQA-HDR-NR, UVQ-1.5, FAST-VQA, Cover, and Dover perform slightly worse (SROCC between 0.55 and 0.61), with all of them mainly struggling to integrate the SCST results.
The LLM-based VQA model Q-Align performs much worse than FineVQ.
This likely stems in part from the different input processing, which scales the input frames to 224~px, compared to 448~px for FineVQ, before passing them to the image encoder, impacting the performance at this high resolution. 
The results change slightly for C0, with MaxVQA showing the highest within-degraded C0 results (77\%) of all NR metrics.
Meanwhile, most other better performing NR models show fairly large performance drops for within-degraded compared to within-sequence, such as FineVQ (82\% $\rightarrow$ 64\%) or FasterVQA (83\% $\rightarrow$ 71\%).

\subsection{AVT-VSR-2}

\begin{figure}
    \centering
    \includegraphics[height=0.82\linewidth]{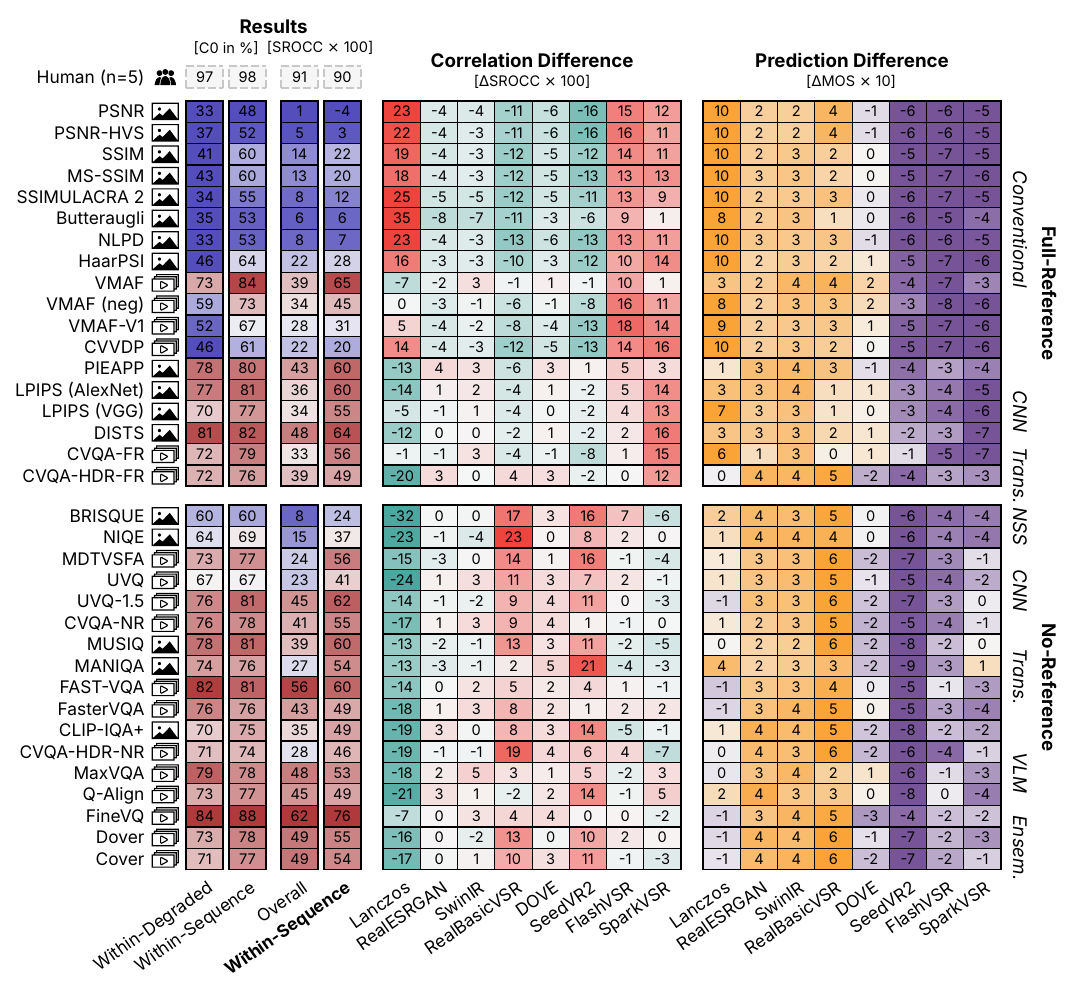}
    \Description{
    The figure shows the results analogous to \ref{fig:avt-vsr-1_winged}
    }
    \caption{Results for AVT-VSR-2 (same concept as Fig. \ref{fig:avt-vsr-1_winged}).}
    \label{fig:avt-vsr-2_winged}
\end{figure}

For AVT-VSR-2 the overall performance of both FR and NR models is fairly weak, with SROCC below 0.49 for FR and below 0.63 for the tested NR models.
Compared to AVT-VSR-1, the results are much weaker for the FR models (0.73 $\rightarrow$ 0.48), while they are closer for the NR models (0.54 $\rightarrow$ 0.62).
This can be explained by the narrower range of quality levels in this new test.
Having large quality differences (from the choice of input degradations) can inflate the correlation coefficients for models with access to a reference, without necessarily measuring their ability to rank different upscalers.
For FR models only the CNN- (\& transformer-) based models as well as VMAF show a weak correlation, while the other conventional methods completely fail to correlate with the subjective results.
The NR results are slightly better, with FineVQ and FAST-VQA outperforming the rest.

Looking towards the within-degraded and within-sequence results the trends only change slightly.
VMAF performs best for within-sequence SROCC, with other conventional FR metrics (besides VMAF (neg)) again failing completely (SROCC below 0.32).
It is notable that while VMAF performs best in terms of within-sequence SROCC, there is a drop-off for its within-degraded results, with a C0 going from 84\% to 73\%.
The three next best performing FR models (DISTS, PieAPP and LPIPS (Alex)) show a smaller drop ($\Delta$C0 $\leq 4\%$).
This signals that while VMAF is able to predict the underlying encoding differences, it is less accurate at predicting the differences between the upscalers on a given source.
For NR, the best performing methods generally show a smaller difference between within-sequence and within-degraded C0.
FineVQ shows the best performance across all metrics tested here, with it being the NR metric with the smallest correlation difference when removing Lanczos from the set.
FAST-VQA, MUSIQ and UVQ-1.5 perform slightly worse and show a much higher reliance on predicting Lanczos correctly (with the SROCC dropping between 0.13 and 0.14 when it is removed).
This in turn means that the models are mainly able to predict the relatively lower quality of Lanczos compared to the VSR scaled videos, but not the actual differences between the super-resolution techniques in this test.
This is not visible in the AVT-VSR-1 test, as its high-quality uncompressed videos upscaled with Lanczos often received higher ratings than lower quality videos upscaled with VSR (see Fig. \ref{fig:vsr_method_comparison_per_source}), which is typically not predicted by the tested metrics.

Overall the previously mentioned trend of CNN-based FR models generally outperforming the other FR models can be seen here as well.
Most FR models, especially the conventional models, overpredict the results of Lanczos likely due to the VSR methods introducing new detail, which is seen as error by pixel-based models. 
SparkVSR, which sometimes provides overly stylized results, is a large reason for reduced performance of most CNN-based FR models besides PieAPP ($\Delta$ SROCC between 0.13 and 0.16), due to it being underpredicted.
Conceptually this could be explained as these models detect the slight content change (e.g. stronger lipstick, more ``cartoonish'' look or more defined facial features), though human participants may or may not prefer the changes.
For AVT-VSR-2 the prediction differences especially for NR models show a clear trend of overpredicting the other deep-learning-based VSR methods while underpredicting the diffusion-based ones, with average MOS differences of over 1.0 between RealBasicVSR and SeedVR2.
This roughly matches the actual MOS differences between the two upscalers (see Fig. \ref{fig:avt-vsr-2_method_comparison}), meaning that the models mostly estimate the same scores for the two upscalers, disregarding the actual quality differences.

\begin{figure}
    \centering
    \includegraphics[width=0.85\linewidth]{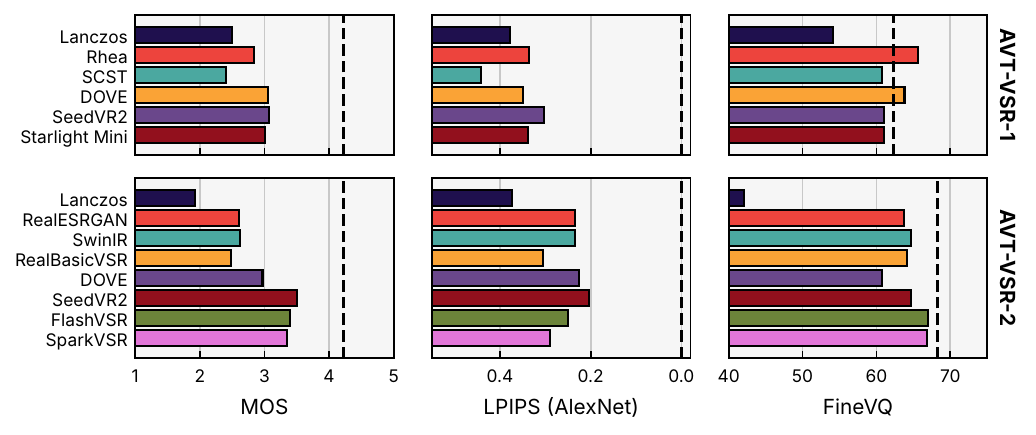}
    \Description{
    The plot shows the upscalers of both dataset on the left and then the MOS, LPIPS (AlexNet) and FineVQ results as bar charts.
    }
    \caption{Mean MOS and metric scores per upscaler for AVT-VSR-1 and AVT-VSR-2.}
    \label{fig:avt-vsr_mean_mos_vs_metrics}
\end{figure}

To visualize the findings, Figure \ref{fig:avt-vsr_mean_mos_vs_metrics} shows the average results for two of the best performing FR and NR models (LPIPS (Alex) and FineVQ) compared to the MOS.
This mirrors the way new VSR methods are often compared in the literature \cite{chen_doveefficientonestep_2025,zhuang_flashvsrrealtimediffusionbased_2026}, with the mean across a set of sequences being used to rank methods.
However, even though both outperformed other NR and FR methods across tests the discussed biases lead to very different results.
A ranking solely based on these results would overestimate the differences between SeedVR2 and DOVE/Starlight Mini (AVT-VSR-1) and underestimate SparkVSR compared to the ISR models RealESRGAN and SwinIR (AVT-VSR-2) for LPIPS (Alex).  
Meanwhile, using FineVQ would lead to picking Rhea as the best-performing AVT-VSR-1 model while severely underestimating DOVE compared to the other AVT-VSR-2 VSR methods.
The biases are more different between no-reference and full-reference models and similar within the FR / NR groups (especially visible in Fig. \ref{fig:avt-vsr-2_winged}).
It is therefore unlikely that using multiple NR/FR quality models would cancel out these biases.

\subsection{Cross-Dataset}

\begin{figure}
    \includegraphics[height=0.82\linewidth]{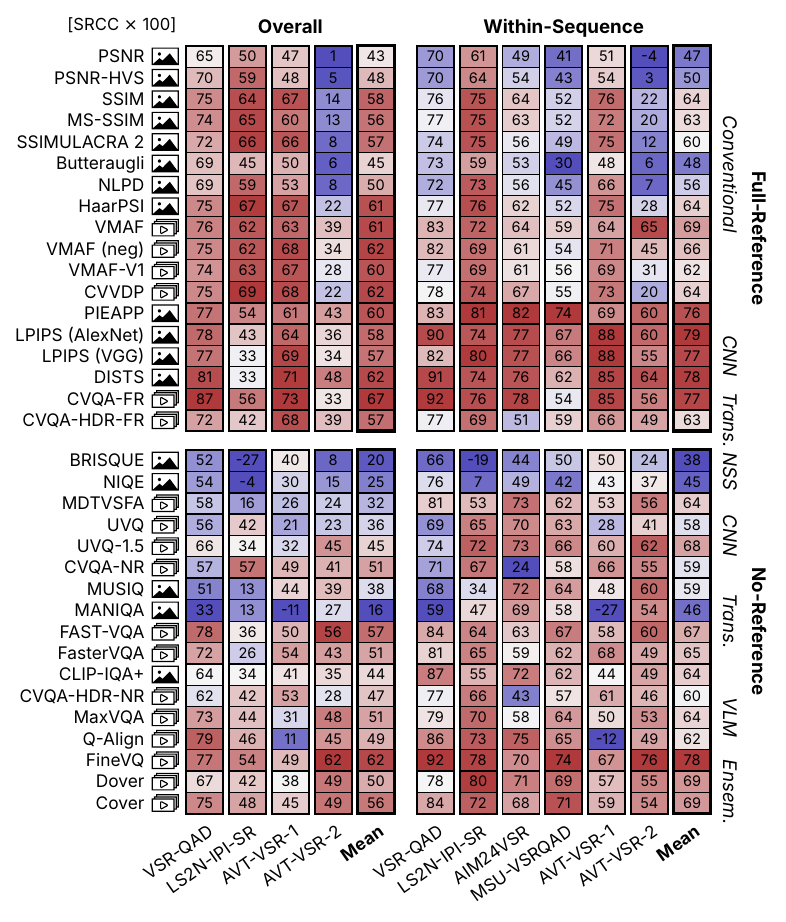}
    \Description{
    Quality model results analogous to \ref{fig:avt-vsr-1_winged} and \ref{fig:avt-vsr-2_winged} but split into overall and within-sequence with additional mean columns for each.
    }
    \caption{Benchmark results (SROCC) across six publicly available VSR datasets.}
    \label{fig:cross-datasets_overview}
\end{figure}

To further explore how well video quality models perform on upscaled videos across different datasets, four of the previously introduced public VSR datasets are analyzed together with the two AVT sets.
The videos were reevaluated using the same suite of quality models to allow for comparisons between each of them.
Figure \ref{fig:cross-datasets_overview} shows the overall SROCC results split by dataset and averaged ($\mu$SROCC) across all datasets in each category. %
When comparing the per-metric results, SROCC values should be interpreted relative to the other results on the same dataset (or mean), as the quality ranges and therefore discriminability might be different.
Similar to the evaluation in the previous section the results are split into overall and within-sequence. 
The overall results are not shown for AIM-24-VSR and MSU-VSRQAD as they only provide per-source subjective scores.
C0 cannot be calculated as none of the external datasets besides LS2N-IPI-SR provide information about the subjective ratings or rating variance to select significantly different PVS pairs.

The SROCC results for the quality models applied to the whole dataset (\textit{Overall}) show the conventional FR quality models outperforming the CNN-based ones for LS2N-IPI-SR (0.69 CVVDP / 0.63 VMAF-V1 $\leftrightarrow$ 0.54 PieAPP / 0.43 LPIPS (Alex)), with the compression focused CVQA-FR performing slightly better (0.56).
This is likely in part due to the stronger influence of compression artifacts, as the videos are compressed after upscaling, which these models typically perform better on~\cite{gushchin_lehacvqaddatasetenable_2025}.
For VSR-QAD most models perform better than for the other sets (0.87 for CVQA-FR), showing that older VSR methods (pre-2021~\cite{zhou_databasemodelvisual_2024}) with little degradation in preprocessing might be easier to assess for quality models. %

For the within-sequence results it is clear that the conclusion reached for AVT-VSR-1/2 holds true: CNN-based FR models (LPIPS, DISTS, PieAPP, CVQA-FR, with $\mu$SROCC of 0.76--0.79) outperform the conventional approaches ($\mu$SROCC $\leq$ 0.69).
There are some outliers, with PieAPP outperforming the rest for MSU-VSRQAD while performing worse for AVT-VSR-1 and VSR-QAD.
VMAF performs worse than the CNN-based models across the datasets ($\mu$SROCC 0.69) with AVT-VSR-2 being the outlier.
The no-enhancement-gain variant, which helps to better predict the oversharpened results of SCST in AVT-VSR-1, reduces the performance on all other sets (0.69 $\rightarrow$ 0.66), especially for AVT-VSR-2 partially due to it underpredicting the also sharpened but better rated SparkVSR.
So while conceptually the discounting of enhancing effects such as sharpening could be helpful for assessing VSR methods, the effect does not seem to consistently improve the results here.

The NR WS results show different behavior across the datasets. 
For VSR-QAD, LS2N-IPI-SR, AIM-24-VSR, MSU-VSRQAD, and AVT-VSR-2 the NR models perform similar or slightly worse compared to FR, while for AVT-VSR-1 there is a large performance drop, from a SROCC of around 0.88 to 0.68.
This can be partially explained by the large range of used encoding qualities ranging from highly compressed 360p to uncompressed 720p with fairly large steps in between.
This shifts the focus of the within-sequence comparison from the difference between the various upscalers towards the differences between the degradations.
The reconstruction quality is typically tied to the input quality, which leads to FR models performing better if they correctly predict the differences between the degraded versions.
FineVQ is the only NR metric that achieves similar or at times better results than the CNN-based FR metrics ($\mu$SROCC 0.78) followed by Dover, Cover, UVQ-1.5 and FAST-VQA (with $\mu$SROCC 0.67--0.69).
Q-Align, which is also LLM-based like FineVQ, reaches lower $\mu$SROCC of 0.62. 
This is mostly due to the AVT-VSR-1 results, which likely stem from its input resolution (see Sec. \ref{sec:avt-vsr-1_intrumental}).
For the additional datasets it performs better, with it achieving the highest NR SROCC for AIM-24-VSR (0.75), showing that LLM-based video quality assessment has potential for VSR assessment.

\section{Conclusion and Future Work}

With the rapid development of new video super-resolution methods the choice of quality models used to compare them is critical.
Newer VSR methods, aware of the limitations of just using PSNR or SSIM, include a wider range of full- and no-reference models.
The two subjective datasets presented in this paper highlight the issues when using these quality models for video super-resolution evaluation.
Of the currently used quality models, most only show low correlation coefficients and correct classification rates, while also showing large biases, making them unreliable for method validation.
These biases are also unlikely to be alleviated by using multiple FR or NR models, as they tend to be shared across models of multiple architectures.
LPIPS and DISTS both belong to the best performing group of CNN-based FR models, showing overall higher correlation coefficients and smaller biases than most other tested models.
The NR LLM-based model FineVQ showed the only competitive performance, making it a potentially better candidate than other currently used NR methods.
The trends suggest that for FR models comparing different representations of reference and distorted videos can be beneficial, as it avoids overestimating the effects of small pixel-space differences.
However, despite avoiding these spatial alignment issues, most tested no-reference models generally showed worse performance. 
This is likely due to them being designed to detect conventional distortions, such as loss of detail, and therefore overestimating hallucinated or \textit{``wrong''} details, as these are less represented in their training datasets.
Due to these issues, the tested current quality models are insufficient for validating new VSR methods without additional subjective testing.
Even a small scale test (e.g. with five participants) shows far greater alignment.

The datasets provided in this paper can be used to evaluate future quality models, however, there is still potential for larger datasets that can also be used for training quality models. 
The results have shown that the performance of the tested upscalers and quality assessment models heavily depends on the different source sequences and VSR methods used.
Future datasets should therefore combine these learnings by including more VSR methods and using a more complex degradation pipeline that applies a single, different degradation per source video. 
This would allow for better source variability without the ambiguity between within-sequence and within-degraded results.
The current work also was not designed to localize the specific artifacts both human observers and quality models respond to, as it only provides one score per video.
Future work should therefore focus on identifying the spatial or temporal regions where the most noticeable artifacts occur, in order to better guide quality model development.

\begin{acks}
This work is part of ``AG Wissenschaftliches Rechnen'' of TU Ilmenau.
\end{acks}

\printbibliography

\newpage

\appendix

\section{Upscaler Settings}

Tables \ref{tab:avt-vsr-1_upscaler_settings} and \ref{tab:avt-vsr-2_upscaler_settings} give an overview of the settings used for the different upscalers in both studies. 
The settings were manually optimized to fit within the resource constraints of an A100 40GB GPU.

\begin{table}[h]
\centering
\footnotesize
\begin{tabularx}{\linewidth}{l|X}
\toprule
\textbf{Upscaler} &  \textbf{Settings} \\
\midrule
Lanczos & FFmpeg | a: 5  | SWS Flags: lanczos+accurate\_rnd+bitexact \\
Topaz Rhea  & Default Parameters \newline\url{https://www.topazlabs.com/}\\
Starlight Mini  & Scaling of 360p to 540p as model only allows 2-4$\times$  scaling \newline\url{https://www.topazlabs.com/}\\
SCST &  Temporal Batch Size: 8 frames | Temporal Overlap: 1 frame | Inference Steps: 20\newline\url{https://github.com/ssj9596/SCST/} (Commit: d738565)\\
DOVE& Temporal Batch Size: 128 frames | Temporal Overlap: 64 frames | Spatial Tiles: 9 | Spatial Tile Overlap: 256~px | Spatial Tile Blend: 64~px\newline\url{https://github.com/zhengchen1999/DOVE} (Commit: 0abfc5f) \\
SeedVR2& Model: SeedVR2 7B FP16 | Temporal Batch Size: 25 frames | Temporal Overlap: 12 frames | Spatial Tiles: 9 | Spatial Tile Overlap: 256~px \newline\url{https://github.com/numz/ComfyUI-SeedVR2_VideoUpscaler} (Commit: 4490bd1) \\
\bottomrule
\end{tabularx}
\caption{Settings used for the different VSR methods in AVT-VSR-1.}
\label{tab:avt-vsr-1_upscaler_settings}
\end{table}

\begin{table}[h]
\centering
\footnotesize
\begin{tabularx}{\linewidth}{l|X}
\toprule
\textbf{Upscaler} &  \textbf{Settings} \\
\midrule
Lanczos & FFmpeg | a: 5  | SWS Flags: lanczos+accurate\_rnd+bitexact \\
RealESRGAN& Model: RealESRGAN\_x4plus\newline\url{https://github.com/xinntao/Real-ESRGAN} (Commit: a4abfb2)\\
SwinIR& Model: 003\_realSR\_BSRGAN\_DFOWMFC\_s64w8\_SwinIR-L\_x4\_GAN | Task: RealSR \newline\url{https://github.com/JingyunLiang/SwinIR} (Commit: 6545850)\\
RealBasicVSR&  Model: RealBasicVSR\_x4 | Temporal Batch Size: 96 frames | Temporal Overlap: 32 frames\newline\url{https://github.com/ckkelvinchan/RealBasicVSR} (Commit: b908e08)\\
DOVE& Temporal Batch Size: 192 frames | Temporal Overlap: 64 frames | Spatial Tiles: 2 (horizontal split) | Spatial Tile Overlap: 256~px | Spatial Tile Blend: 64~px\newline\url{https://github.com/zhengchen1999/DOVE} (Commit: 0abfc5f) \\
SeedVR2& Model: SeedVR2 7B FP16 | Temporal Batch Size: 97 frames | Temporal Overlap: 16 frames \newline\url{https://github.com/numz/ComfyUI-SeedVR2_VideoUpscaler} (Commit: 4490bd1) \\
FlashVSR & Model: FlashVSR V1.1 Tiny Long | Sparse Ratio: 2.0 | Local Range: 11 | Color Fix: True\newline\url{https://github.com/OpenImagingLab/FlashVSR} (Commit: b527c6f)\\
SparkVSR & ISR Mode: PiSA-SR | Guidance Scale: 1.0 | Keyframe Spacing: 48 frames | Temporal Batch Size: 64 frames | Temporal Overlap: 16 frames | Prepend: 16 frames\newline\url{https://github.com/taco-group/SparkVSR} (Commit: 1975fe8)\\
\bottomrule
\end{tabularx}
\caption{Settings used for the different VSR methods in AVT-VSR-2.}
\label{tab:avt-vsr-2_upscaler_settings}
\end{table}

\section{Attributions}\label{appendix:licenses}

The following part covers the licensing information for the clips used for the AVT-VSR-1 and AVT-VSR-2 datasets.

\paragraph{Nature1k \cite{ghasempour_nature1krawbeauty_2025}} 
The sequences \textit{Clouds} and \textit{Flower} are licensed under the Creative Commons Attribution-NonCommercial 4.0 International License and can be downloaded from \url{https://cd-athena.github.io/Nature-1k/}.

\paragraph{Netflix}
The sequences \textit{Detective} (Meridian), \textit{Sparks15} (Sparks) and \textit{Water} / \textit{Fountain} (Chimera) are licensed under the Creative Commons Attribution 4.0 International Public License and can be downloaded from \url{https://opencontent.netflix.com/}.

\paragraph{NTIA}
The sequence \textit{Pumpkins} stems from \textit{NTIA Vignette Farmers Market Pumpkins 3D} and can be downloaded from \url{https://www.cdvl.org/members-section/view-file/?videoid=2638}. The sequence is only licensed for research use (\url{https://www.cdvl.org/license/}).

\paragraph{AVT \cite{ramachandrarao_avtvqdbuhd1largescale_2019}}
The sequences \textit{Vegetables}, \textit{Giftmord} and \textit{Daydreamer} are original to the AVT-VQDB-UHD-1 dataset and licensed under CC BY-NC 4.0 (\url{https://github.com/Telecommunication-Telemedia-Assessment/AVT-VQDB-UHD-1}).

\paragraph{AVT8K \cite{keller_avtvqdbuhd2hdropen8k_2024}}
The \textit{Cafe} sequence is from the \textit{AVT-VQDB-UHD-2-HDR} dataset available at \url{https://qualinet.github.io/databases/video/avt_vqdb_uhd_2_hdr/} and licensed under Attribution-NonCommercial 4.0 International (CC BY-NC 4.0).

\paragraph{GVS \cite{barman_gamingvideosetdatasetgaming_2018}}
The \textit{FIFA} and \textit{Hearthstone} sequences are from the \textit{GamingVideoSET}, accessible at \url{https://sites.google.com/view/ku-wmn/datasets/gamingvideoset} and available for non-commercial purposes.

\paragraph{Blender}
The \textit{Blender} sequences \textit{BigBuckBunny} (Big Buck Bunny, CC BY 3.0, \url{https://peach.blender.org/}), \textit{Laundromat} (Cosmos Laundromat, CC BY 3.0, \url{https://gooseberry.blender.org/}), \textit{Abyss} (Elephants Dream, CC BY 2.5, \url{https://orange.blender.org/}) and \textit{Robot} (Tears of Steel, CC BY 3.0, \url{https://mango.blender.org/}) are licensed under Creative Commons Attribution.

\paragraph{CDVL / SVT}
The \textit{ParkPlay} sequence is provided by \textit{Sveriges Television AB}, licensed for research (\url{https://www.cdvl.org/license/}) and available at \url{https://www.cdvl.org/members-section/view-file/?videoid=2954}.

\end{document}